\documentclass[preprint,pteplogo]{ptephy_v2}%%%%%% to generate preprint number with ptep logo
\preprintnumber{XXXX-XXXX}

\usepackage{boites}
\numberwithin{equation}{section}
\usepackage{amsmath}	% required for `\align' (yatex added)

\usepackage{amsmath}
\usepackage{amssymb}
\usepackage{cases}
\usepackage{bm}
\usepackage[subrefformat=parens]{subcaption}

\usepackage{version}	% required for `\comment' (yatex added)
\begin{document}
\title{
Can the adiabatic time-dependent Hartree--Fock equation be solved from a potential minimum?
(I)\\
--- ``Non-uniqueness'' of the solution ---
}

\author[1,2,3]{Koichi Sato} 
%\author{\name{\fname{Koichi} \surname{Sato}}{1} 
%\name{\fname{Second} \surname{Author}}{2,\dag}, 
%and \name{\fname{Third} \surname{Author}}{3,\ast,}
%\thanks{These authors contributed equally to this work}
%}

\affil[1]{Faculty of Education, Kochi University, Kochi 780-8520, Japan}
\affil[2]{RIKEN Nishina Center, Wako 351-0198, Japan}
\affil[3]{Research Center for Nuclear Physics (RCNP), Osaka University, Ibaraki 567-0047, Japan}

%\address{\affil{1}{Department of Physics, Osaka City University, Osaka 558-8585, Japan}
% %\affil{2}{Second author address}
% %\affil{3}{Third author address}
%\email{satok@sci.osaka-cu.ac.jp}}

\begin{abstract}
We investigate the non-uniqueness of the solution to the Villars ATDHF equation
by rewriting it to a differential equation for the collective-coordinate operator
on the basis of the ASCC theory.
We show that, regardless of the specific microscopic Hamiltonian, 
arbitrary constants in the general solution 
% in the neighborhood of an equialibrium point of the collective potential,
around an equilibrium point of the collective potential
remain undetermined by the initial condition,
depending on the curvature of the collective potential and the mode of interest.
%contain arbitrary constants that are determined from the initial
%condition. The number of the arbitrary constants depends on the curvature of the
%potential and the mode of interest.
At a potential minimum, the solution for the lowest mode contains undetermined
arbitrary constants, that may cause numerical instability.
%We presrnt a method for uniquely determining the solution in the neighborhood of
%a potential equilibirum point. 
The results of this analysis also hold for
the ASCC theory including the second-order collective operator $\hat Q^{(2)}$.
We propose a prescription to determine the solution around a potential equilibrium point uniquely.
\end{abstract}

\subjectindex{xxxx, xxx}

\maketitle

\section{Introduction}

It has been a long-standing problem to construct a microscopic theory for the large-amplitude
collective motion in atomic nuclei.
Toward this goal, several versions of the adiabatic time-dependent
Hartree--Fock (ATDHF) theory
had been proposed in the 1970's. However, they encountered numerical
difficulties such as non-uniqueness of the solution
%, that prevented the practical applications
 (see Refs. \cite{Klein1991,Matsuyanagi2010, Nakatsukasa2016} for reviews).  
To overcome the difficulties of the ATDHF theories,
Matsuo et al proposed the adiabatic self-consistent
collective-coordinate (ASCC) theory \cite{Matsuo2000},
which is an adiabatic approximation to the self-consistent
collective-coordinate (SCC) theory \cite{Marumori1980} and also can be regarded 
as an advanced version of the adiabatic time-dependent
Hartree--Fock--Bogoliubov (ATDHFB) theory.
In solving the basic equations of the ASCC theory including the pairing correlation,
Hinohara et al encountered a numerical instability under some continuous transformation, 
under which the basic ASCC equations are (approximately) invariant~\cite{Hinohara2007}.
This symmetry was called gauge symmetry, as the transformation changes the phase of the state vector.
%Hinohara et al found that, in the ASCC theory with the pairing correlation,
%numerical instability associated with the gauge symmetry occurs.
They proposed a gauge-fixing prescription to avoid the instability
and successfully applied the theory to the shape coexistence/mixing phenomena \cite{Hinohara2008,Hinohara2009}. 
After the successful application to the structure calculations, the ASCC theory was also applied to nuclear reactions \cite{Wen2016,Wen2017, Wen2020, Wen2022}.
In Refs. \cite{Sato2015, Sato2017a}, we analyzed 
the gauge symmetry and its breaking in the ASCC theory 
on the basis of the Dirac--Bergmann theory of constrained systems. 
We showed that the gauge symmetry is partially broken by the adiabatic expansion, 
and that it was  retained by including the higher-order
collective operators in the adiabatic expansion, that had been ignored in the conventional 
ATDHFB and ASCC theories.

The state vector in the ATDHF and ASCC theories without the pairing
correlation is given by
\begin{align}
|\phi(q)\rangle= e^{i\hat G(q,p)}|\phi(q)\rangle.
\end{align}
According to the generalized Thouless theorem~\cite{Thouless1960,
 Rowe1980, Ring1977, Suzuki1983}, 
 $\hat G$ can be written in terms of only $a^\dagger a^\dagger$ and $aa$
 terms (A-terms).
In Hinohara's gauge-fixing prescription, the commutativity $[\hat Q, \hat N]=0$ is required, 
that implies
that one needs  to include $a^\dagger a$ and $aa^\dagger$ terms (B-terms) in $\hat Q$ in contrast with the theorem. 
We elucidated the relation of $a^\dagger a$ terms to the higher-order terms
in $\hat G$
\cite{Sato2017b}.  
In Ref. \cite{Sato2018}, 
we proposed the ASCC theory including the second-order collective operator $\hat Q^{(2)}$
and applied it to the Lipkin model without the pairing correlation. 
It is found that, for the low-lying states, both of the calculations
with and without $\hat Q^{(2)}$ reproduce the exact solution, 
but that, with $\hat Q^{(2)}$ included,
the agreement with the exact solution is good even for the higher excited states,
while the deviation from the exact solution becomes larger in the case without $\hat Q^{(2)}$.
It is noteworthy that the second-order operator $\hat Q^{(2)}$ can contribute
to the inertial mass and the equations of motion even in the case without the pairing correlation,
although $\hat Q^{(2)}$ was first introduced to retain the gauge symmetry in the case including
the pairing correlation.
While the equation of motion is expanded up to $O(p^2)$
in the conventional ASCC theory, the second-order operator $\hat Q^{(2)}$ 
had not been taken into account.

In the ASCC theory including the second-order operator $\hat Q^{(2)}$,
we solve an ordinary differential equation (ODE) for the first-order collective-coordinate 
operator $\hat Q^{(1)}$.
As we shall see in this series of papers, 
in solving the initial value problem for this ODE, 
numerical instability can occur.
In fact, the numerical instability that the past ATDHF studies
encountered \cite{Goeke1981},
in particular, those involving the Villars ATDHF equations \cite{Villars1977}, 
is thought to stem from essentially the same source 
as that in the ASCC theory with $\hat Q^{(2)}$.
%The numerical instability in this theory is thought to stem from essentially the same source as that encountered in calculations based on the earlier Theory A
%The cause of the instablity is thought to be shared with the ATDHF
%Among sevral versions of the ATDHF equation, 
%we shall focus on the equations proposed by Villars  shown below.
The Villars ATDHF equations are given by
\begin{align}
 \delta \langle \phi(q)|\hat H -\partial_q V\hat Q(q)
  |\phi(q)\rangle =0,
\label{eq:Villars 1}
\end{align}
\begin{align}
 \delta \langle \phi(q)|[\hat H , \hat Q(q)] 
-\frac{1}{i}\hat P/M(q) |\phi(q)\rangle =0.
\label{eq:Villars 2}
\end{align}
%The Villars ATDHF equations and the two of the ASCC equations are
%formally identical.
While Villars proposed to solve Eqs. (\ref{eq:Villars 1}) and (\ref{eq:Villars 2})
 with a global iteration procedure \cite{Villars1977},
in the Goeke--Reinhard ATDHF theory, they proposed to add one condition called
the validity condition to the set of equations, and solve them as an initial-value problem
\cite{Goeke1978,Reinhard1978, Reinhard1979}. 
As shown in Sec. 2, the Villars equations are formally identical with
the $O(1)$ and $O(p)$ equations of motion in the conventional ASCC
theory, which are called the moving-frame HF and moving-frame RPA equations.
However, there is an important difference between the ATDHF and ASCC theories
in the treatment of the collective momentum operator $\hat P$.
In the Villars and Goeke--Reinhard ATDHF theories, 
it is treated as the differential operator with respect to $q$ as shown below.
\begin{align} 
\hat P |\phi(q)\rangle= i\frac{\partial}{\partial q} |\phi(q)\rangle .
\label{eq:Villars 3}
\end{align}
Goeke et al tested several ATDHF theories with a potential landscapes model 
and found that Villars' global iteration procedure did not converge due to the inherent
instability \cite{Goeke1981}. It was also shown that, in the the Goeke--Reinhard ATDHF theory, 
while the integration of the Villars equation in the downhill direction is numerically stable,
the integration in the uphill direction from a Hartree--Fock (HF) minimum 
is numerically unstable, that prevents one from obtaining the unique solution.
Moreover,
Mukherjee and Pal analytically proved that, 
in the case of the three-level Lipkin model, the solution to the Villars
equation is no unique \cite{Mukherjee1981}.
In response, Yamamura et al countered that the solution is not uniquely determined
because the canonicity condition is not taken into account \cite{Yamamura1984}.
In Ref. \cite{Mukherjee1985},
Mukherjee and Pal then rebutted Yamamura's argument,
contending that one should avoid the non-uniqueness of the solution by
eliminating $\partial_q\hat Q$ with use of the $O(p^2)$ equation of motion.
This prescription to eliminate $\partial_q\hat Q$  was proposed in Ref. \cite{Mukherjee1982},
and is adopted in the conventional ASCC theory \cite{Matsuo2000}.
%
%Both in the ATDHF and ASCC theories, 
%the equations of motion are derived from the adiabatic expasion of 
%the time-dependent variational principle called 
%the invariance principle of Schr\"odinger equation.
%As mentioned above, the $O(1)$ and $O(p)$ equations of motion in the convential ASCC theory
%are identical with those in the ATDHF theory. 

In the ASCC theory, $\hat P$ is treated as an unknown operator. 
%one more equation is required to determine it.
The third equation to determine $\hat P$ is obtained by taking a linear combination of the $q$-derivative of the
$O(1)$ equation and the $O(p^2)$ equation of motion and eliminating $\partial_q\hat Q$.
The $O(p)$ and $O(p^2)$ equations thus obtained 
are called the moving-frame (Q)RPA equations, which are in the form of an standard 
eigenvalue problem and can be stably solved.
This feature that a subset of the equations of motion forms an eigenvalue problem 
is also inherited by the CHFB+LQRPA method \cite{Hinohara2010b}. 
It is an approximate version of the ASCC theory and have been successfully 
applied to shape coexistence/mixing, shape transition, and nuclear reaction
\cite{Sato2011,Hinohara2011,Sato2012,Yoshida2011, Washiyama2021,Washiyama2024}.
In the ASCC theory including the second-order collective operator $\hat Q^{(2)}$
\cite{Sato2018},
the four equations, the $O(1)$, $O(p)$, and  $O(p^2)$
expansions of the time-dependent variational principle (\ref{eq:TDVP}), and the $q$-derivative of the $O(1)$ are treated
as independent equations of motion, two of which involve 
$\partial_q\hat Q^{(1)}$ and form a differential equation for $\hat Q^{(1)}$.
This contrasts with the Villars equation of $O(p)$ (\ref{eq:Villars 2}), which
is a differential equation for the state vector $|\phi(q)\rangle$.

We have considered three sets of equations of motions so far.
The first one is the Villars equations, the second the conventional ASCC equations,
and the third the ASCC equations including $\hat Q^{(2)}$.
(%Strictly speaking,
Note that
there are two approaches for the first one: Villars' and Goeke and Reinhard's.)
We shall consider yet another approach. 
In this fourth approach, we adopt %Eqs. 
the $O(1)$ and  $O(p)$ equations of motion %[Eqs.
(\ref{eq:moving-frame HF}) and (\ref{eq:moving-frame RPA1 wo Q2}), %respectively],
and the $q$-derivative of the $O(1)$ equation (\ref{eq:moving-frame
HF}) as the set of equations of motion.
This may be called the ASCC theory without the $O(p^2)$ equation of
motion.
As we show in this paper,
the $O(p)$ equation and the $q$-derivative of the $O(1)$ equation 
can be reduced to one ordinary differential equation (ODE) for $\hat Q$.
%[or strictly speaking, one ODE for the vector $\bm Q^{(1)}$, 
%whose components are given by $Q_{\mu\nu}^{(1)}$ in Eq.(\ref{eq:Q1 in terms of aa})]. 
Then, the equations of motion consist of two equations: 
the moving-frame HF equation and the ODE for $\hat Q$. 
This can also be regarded as a reformulation of the Villars equations on the basis of the ASCC theory.
Surprisingly, in the case of the ASCC theory with $\hat Q^{(2)}$, 
the three equations of motion other than the $O(1)$ equation can be reduced 
to a similar ODE for $\hat Q^{(1)}$ by eliminating $\hat P$ and $\hat Q^{(2)}$.
As shown in Sec. 3, these two ODEs in the third and fourth approaches
are of the same form, aside from 
the numerical coefficients and the contribution from the curvature term.
When they are solved from a potential equilibrium point, numerical instability occurs.
As the fourth approach can be regarded as the reformulation of the Villars equations,
elucidation of the cause of the numerical instability in the ODEs for $\hat Q$
leads to understanding the reason for the numerical instability in the past ATDHF studies.

In this series of papers, we first investigate the numerical instability
in the ASCC equations without the $O(p^2)$ equation
(the reformulated Villars equations),
but the obtained results also apply to the ASCC theory with $\hat
Q^{(2)}$.
%,because in both of the cases the sets of equations of motion are reduced 
%to equations of the same form as mentioned above.  
Beyond clarifying the reasons behind the numerical difficulties encountered in the ATDHF studies,
our further goal is to develop a practical numerical scheme to determine the collective path within the ASCC theory including $\hat Q^{(2)}$.
As we shall see in this series of papers, the numerical instability stems from
the non-uniqueness of the solution around a potential equilibrium point 
and the error growth at ordinary (non-equilibrium) points.
In this paper, we focus on the former, the non-uniqueness of the solution, 
and the latter will be analyzed in the following paper \cite{Sato2026b}.
Below, we shall refer to the present and following papers as (I) and (II), respectively.
While Mukherjee and Pal's proof \cite{Mukherjee1981} applied only to a
specific model, that is, the three-level Lipkin model \cite{Li1970},
we show that, in the general case,
depending on the curvature of the collective potential and the mode of interest,
some of the arbitrary constants in the general solution to the ODE for $\hat Q$
remain undetermined by the initial condition, which leads to the non-uniqueness of the
solution.
In particular, the solution for the lowest (collective) mode contains
undetermined constants and is non-unique when the ODE is solved from a minimum,
while it is unique when solved from a saddle point or a maximum.
The behaviors around a minimum and a saddle point are consistent with
the past ATDHF calculations mentioned above.
%we establish the proof in the general case
%
The non-uniqueness of the solution stem from the arbitrary constants that are not 
determined by the initial condition.
Conversely speaking, if one imposes additional conditions to fix
%the degrees of freedom of
the arbitrary constants, the solution is uniquely determined. 
We discuss these additional conditions.
In connection with this, we introduce the vectors $\{\bm Q^{(L)}_\lambda\}_\lambda$
dual to $\{\bm Q^{(1)}_\lambda\}_\lambda$ and analyze the ODE for $\bm Q^{(L)}_\lambda$
and the uniqueness of the  solution. 

This paper is organized as follows.
%Sec. 1 is devoted to Introduction.
In Sec. 2, we show the fundamental equations in the conventional ASCC theory
without $\hat Q^{(2)}$ and in the ASCC theory with $\hat Q^{(2)}$.
In Sec. 3, we shall see that the Villars equation of $O(p)$ can be
reformulated into one ODE for $\hat Q$. 
It is also shown that, in the ASCC theory with $\hat Q^{(2)}$,
three of the equations of motion are reduced to a similar ODE for $\hat Q$. 
Then, by linearizing these ODEs around a potential equilibrium point,
we show that the solution of the ODEs can be non-unique.
Here, we focus on the case without the pairing correlation.
In Sec. 4, we introduce the vectors $\{\bm Q^{(L)}_\lambda\}$ dual to $\{\bm Q^{(1)}_\lambda\}$
which satisfy $\bm Q^{(L)}_\lambda (q)\cdot\bm Q^{(1)}_{\lambda^\prime}=\delta_{\lambda\lambda^\prime}$.
We derive the ODE for $\bm Q^{(L)}_\lambda$ and analyze the uniqueness of the solution. 
In Sec. 5, we propose a prescription to obtain the solution at $q=\delta
q$ uniquely 
when the solution around the equilibrium point $q=0$ is non-unique.
In this approach with the ODE for $\hat Q$, the equation to determine the eigenfrequency
$\omega^2_\lambda(q)$ at non-equilibrium points
is not of the form of a standard matrix eigenvalue problem. 
In Sec. 6, we show a method for determining $\omega^2_\lambda(q)$.
Concluding remarks are given in Sec. 7.
In Appendix A, we show the non-uniqueness of the solution to the ODE for $\hat Q$ 
when the pairing correlation is included.
In Appendix B, the $O(p^3)$ equation of motion is given.
In paper (II), we analyze the numerical instability at non-equilibrium
points and discuss a possible algorithm to determine the collective path uniquely 
by solving the ATDHF/ASCC equations from a minimum toward a saddle point. 

%End of Sec. 1
%%%%%%%%%%%%%%%%%%%%%%%%%%%%%%%%%%%%%%%%%%%%%%%%%%%%%%%%%%%%%%%%%%%%%%%%%%%%%%%%%%%5

\section{ASCC theory}

In this section,  we show the basic equations of motion in the ASCC theory.
Here, we focus on the case without the pairing correlation.
%The case with the pairing correlation can be
%analyzed similarly, and it is given in Appendix A.
For the detailed derivation, see Refs. \cite{Matsuo2000} and \cite{Sato2017a}.

\subsection{conventional ASCC equations}

We consider the conventional ASCC theory without the second-order
operator $\hat Q^{(2)}$.
According to the generalized Thouless theorem \cite{Thouless1960, Rowe1980,Ring1977,Suzuki1983},
the state vector in the ASCC theory is given by
\begin{align}
|\phi (q,p) \rangle =e^{i\hat G(q,p)}|\phi (q,p) \rangle.
\end{align}
$\hat G(q,p)$ is written in terms of two-quasiparticle creation and
annihilation operators, $a^\dagger a^\dagger$ and $aa$. 
It is expanded in powers of the collective momentum $p$ up to the first order
in the conventional ATDHF and ASCC theories as follows. %the expansion up to the first order is
%taken into account as in the ATDHF theory.
\begin{align}
 \hat G(q,p) 
=p \hat Q^{(1)}(q)=p \hat Q(q)
\label{eq:G=pQ}
\end{align}
%We omit
The superscript $(1)$ of $\hat Q^{(1)}(q)$, denoting the order of the adiabatic expansion,
%We shall denote $\hat Q^{(1)}$ as $\hat Q$
is omitted in this subsection unless there is a risk of confusion.
As in the ATDHF theory,
the equations of motion in the ASCC theory are derived from 
the invariance principle of the Sch\"odinger equation,
\begin{align}
 \delta\langle \phi(q,p)|i\partial_t -\hat H |\phi(q,p)\rangle = 0,
\label{eq:TDVP}
\end{align}
by substituting Eq. (\ref{eq:G=pQ}) and expanding it
in powers of $p$.
In the conventional ASCC theory, the equations of motion consist of three equations.
Two of them are the $O(1)$ and $O(p)$ expansions of Eq. (\ref{eq:TDVP}):  
%\noindent
%\underline{The moving-frame HF (mfHF) equation}
\begin{equation}
 \delta \langle \phi(q)|\hat H -\partial_q V\hat Q
  |\phi(q)\rangle =0,
\label{eq:moving-frame HF}
\end{equation}
%$O(p)$の式より、
\begin{equation}
 \delta \langle \phi(q)|[\hat H , \hat Q] 
-\frac{1}{i}B(q)\hat P |\phi(q)\rangle =0.
\label{eq:moving-frame RPA1 wo Q2}
\end{equation}
Here, the collective potential and the inverse mass parameter are given by
\begin{align}
 V(q)&=\langle\phi (q)|\hat H |\phi(q)\rangle ,\\
 B(q)&=
 %\langle\phi (q)|[\hat H, i\hat  Q^{(2)}] |\phi(q)\rangle 
      -\langle\phi (q)|[[\hat H, \hat  Q],\hat Q]
 |\phi(q)\rangle . \label{eq:B(q)} 
\end{align}
With a local scale transformation of $q$, we can move to the coordinate system
with
%a constant inverse mass
%where $B(q)$ is unity everywhere
$B(q) \equiv 1$.
%In this paper, we employ the coordinate system with $B(q)=1$ so
%we can omit $B(q)$ from the expression, 
%while we keep $B(q)$ in some expressions below.
One can easily see that
Eqs. (\ref{eq:moving-frame HF}) and (\ref{eq:moving-frame RPA1 wo Q2})
%the two of equations of motion
in the ASCC theory coincide with the Villars ATDHF equations,
noting that $B(q)=M^{-1}(q)$.
%are the same as those of the ATDHF theory.

An important difference of the ASCC theory from the ATDHF theory is
the treatment of the collective momentum operator $\hat P(q)$.
While it is the differential operator with respect to $q$ in the ATDHF theory,
it is treated as an unknown operator
to be determined by solving the equations of motion in the ASCC theory, which implies that
one more equation is required in addition to Eqs. (\ref{eq:moving-frame HF}) and (\ref{eq:moving-frame RPA1 wo Q2}).
%another equation of motions is introduced
%to determine the collective momentum operator $\hat P$ as well as $\hat Q$,
%which implies that $\hat P$ is treated as an unknown operator in the equation of
%motion in the ASCC theory.
In the conventional ASCC theory,
the third equation of motion is derived as below.
First, we differentiate Eq. (\ref{eq:moving-frame HF}) with respect to
$q$ and obtain
\begin{align}
%& \delta \langle \phi(q)|
%[\hat H -\partial_q V \hat Q^{(1)}, \frac{1}{i}B(q)\hat P]
%-B(q)C(q)\hat Q^{(1)}-\partial_q V B(q)D_q\hat Q^{(1)}
%|\phi(q)\rangle =0,
% \notag\\
%&\Leftrightarrow 
 \delta \langle \phi(q)|
[\hat H, \frac{1}{i}B(q)\hat P]
-B(q)C(q)\hat Q-\partial_q V B(q)D_q\hat Q
|\phi(q)\rangle =0.
\label{eq:dq moving-frame HF eq.}
\end{align}
The covariant derivative of $\hat Q$ is given by
\begin{align}
 D_q \hat Q= \partial_q \hat Q+\Gamma (q)\hat Q,
\end{align}
with
\begin{align}
 \Gamma (q)=-\frac{1}{2}\partial_qB(q)\partial_qV(q).
\end{align}
$C(q)$ is the curvature of the collective potential
\begin{align}
 C=\partial_q^2V(q)-\Gamma(q)\partial_qV=\partial_q^2V(q)+\frac{1}{2B}\partial_qB\partial_qV
 .
\end{align}
One can see that the set of Eqs. (\ref{eq:moving-frame RPA1 wo Q2}) and
(\ref{eq:dq moving-frame HF eq.}) coincides
with the RPA equation with the eigenfrequency squared $\omega^2=BC$ at a potential equilibrium point, where $\partial_qV=0$.
Note that the derivative of $\hat Q_\lambda(q)$ appears in Eq. (\ref{eq:dq moving-frame HF eq.}).
In the conventional ASCC theory, to eliminate this term from the
equations of motion,  the $O(p^2)$ expansion of Eq. (\ref{eq:TDVP}), 
\begin{align}
 \delta \langle \phi(q)|
%[\hat H ,\frac{1}{i}\hat Q^{(2)}]  
[[\hat H,\hat Q], \hat Q] 
-2B(q) D_q\hat Q %\notag \\
|\phi(q)\rangle =0,
\label{eq:p^2 EoCSM}  
\end{align}
is employed.
%In Eq. (\ref{eq:dq moving-frame HF eq.}),
%In the above equations,
%there appears the $q$-derivative of $\hat Q$.
By taking a linear combination of Eqs. (\ref{eq:dq moving-frame HF eq.}) and (\ref{eq:p^2 EoCSM}), 
one can eliminate $D_q\hat Q$ from the set of the equations of motion
%Thus, we
and obtain the third equation of motion,
\begin{align}
& \delta \langle \phi(q)|
  [\hat H, \frac{1}{i}B\hat P]-B(q)C(q)\hat Q
%  \notag\\
%&\hspace{6em}
-\frac{1}{2}
\partial_q V[[\hat H,  \hat Q],\hat Q]
%+ [\hat H, \frac{1}{i}\hat
% Q^{(2)}] \right.\notag\\
%&\hspace{12em}\left.+\partial_qV\left(
%\hat Q^{(3)}+\frac{1}{2} [\hat Q^{(1)}, \frac{1}{i}\hat Q^{(2)}]\right)\right\}
|\phi(q)\rangle =0. \label{eq:moving-frame RPA2 wo Q2}
\end{align}
%で与えられる。
%
Thus, the conventional ASCC equations of motion
are Eqs. (\ref{eq:moving-frame HF}), (\ref{eq:moving-frame RPA1 wo Q2}) and (\ref{eq:moving-frame RPA2 wo Q2}).
Equation (\ref{eq:moving-frame HF}) is called the moving-frame HF equation,
while Eqs. (\ref{eq:moving-frame RPA1 wo Q2}) and (\ref{eq:moving-frame RPA2 wo Q2})
are called the moving-frame RPA equations.
In the ASCC theory, the canonical-variable conditions for the collective
operators are taken into account. The first-order
canonical-variable condition is given by
\begin{align}
\langle \phi(q)|[\hat Q, \hat P]|\phi(q)\rangle =i,
\end{align}
which is used for the normalization of $\hat Q(q)$ and $\hat P(q)$.

%The moving-frame RPA equations are reduced to an eigenvalue problem, whose eigenvalue
%is $BC=\omega^2$. The collective operators $\hat Q$ and $\hat P$ are obtained as its eigenvectors.

\subsection{ASCC equations with the second-order collective operator $\hat Q^{(2)}(q)$}

While $\hat G$ is expanded up to $O(p)$ in the conventional ATDHF and
ASCC theories, the ASCC theory including the higher-order expansions was
proposed in the previous studies \cite{Sato2017b, Sato2018}.
Here, we shall expand $\hat G$ up to the second order.
\begin{align}
 \hat G(q,p) 
=p \hat Q^{(1)}(q)
+\frac{1}{2}p^2 \hat Q^{(2)}(q) .
%+\frac{1}{3!}p^3 \hat Q^{(3)}(q) 
\end{align}
%
%\noindent
%\underline{The moving-frame HF (mfHF) equation}
The equations of motion in the case with $\hat Q^{(2)}$ consist of the
four equations below.
\begin{equation}
 \delta \langle \phi(q)|\hat H -\partial_q V\hat Q^{(1)}
  |\phi(q)\rangle =0,
\label{eq:moving-frame HF w Q2}
\end{equation}
\begin{equation}
 \delta \langle \phi(q)|[\hat H , \hat Q^{(1)}] 
-\frac{1}{i}B(q)\hat P -\frac{1}{i}\partial_q V \hat Q^{(2)} |\phi(q)\rangle =0,
\label{eq:mfRPA1 with Q2}
\end{equation}
\begin{align}
%& \delta \langle \phi(q)|
%[\hat H -\partial_q V \hat Q^{(1)}, \frac{1}{i}B(q)\hat P]
%-B(q)C(q)\hat Q^{(1)}-\partial_q V B(q)D_q\hat Q^{(1)}
%|\phi(q)\rangle =0,
%\label{eq:1st der. of mfHFB}
%\end{align}
%\delta \langle \phi(q)| [\hat H -\partial_qV\hat Q^{(1)},\hat
% P] -\partial_q^2 V \hat Q^{(1)} -\partial_qV \partial_q \hat Q^{(1)}|\phi
% (q) \rangle =0.
% \notag\\
%&\Leftrightarrow 
 \delta \langle \phi(q)|
[\hat H, \frac{1}{i}B(q)\hat P]
-B(q)C(q)\hat Q^{(1)}-\partial_q V B(q)D_q\hat Q^{(1)}
|\phi(q)\rangle =0,
 % \label
\label{eq:mfRPA2 with Q2}
\end{align}
\begin{align}
%& \delta \langle \phi(q)|\frac{1}{2}[[\hat H,\hat Q^{(1)}], \hat Q^{(1)}] 
%-B(q) D_q\hat Q^{(1)} %\notag \\
%-\frac{i}{2}[\hat H ,\hat Q^{(2)}]  
%-\frac{i}{4}\partial_q V[\hat Q^{(1)} ,\hat Q^{(2)}]  
%|\phi(q)\rangle =0,  \label{eq:p^2 EoCSM}  \notag
% \\
%& \Leftrightarrow 
 \delta \langle \phi(q)|
[\hat H ,\frac{1}{i}\hat Q^{(2)}]  
+ [[\hat H,\hat Q^{(1)}], \hat Q^{(1)}] 
-2B(q) D_q\hat Q^{(1)} %\notag \\
 |\phi(q)\rangle =0.
 \label{eq:p^2 EoCSM w Q2}  
\end{align}
The first equation is the same as in the conventional ASCC theory, and
the third one is its $q$-derivative.
The second-order operator $\hat Q^{(2)}$ contributes to
the second and fourth equations, which are the expansions of 
$O(p)$ and $O(p^2)$, respectively.

%With one more unknown operator $\hat Q^{(2)}$ included, 
%one more equation of motion is required,
%while in the conventional ASCC equations,
%two equations (\ref{eq:dq moving-frame HF eq.}) and (\ref{eq:p^2 EoCSM})
%are reduced to one to eliminate the derivative term $D_q\hat Q^{(1)}$.
%In this case with $\hat Q^{(2)}$, 
%$D_q\hat Q^{(1)}$ remains in the set of equations of motion,
%that leads to an ordinary differential equation (ODE) for $\hat Q^{(1)}_\lambda(q)$.
%Therefore, we shall treat $D_q\hat Q^{(1)}$ as it is and
%employ the four equations above as the set of equations of motion.
%That means that
%The conventioal ASCC equation consist of the moving-frame HF and
%moving-frame RPA equaions, and the latter can be written as
%a standard matrix eigenvalue problem of the form $\bm M\bm Q=\omega^2 \bm Q$.
%With $\hat Q^{(2)}$ included, 
%the ``moving-frame RPA equations'' are no longer
%such a standard eigenvalue problem but an ODE for $\hat Q^{(1)}(q)$.

With one more unknown operator $\hat Q^{(2)}$, 
one more equation is required than in the conventional ASCC theory.
If we take a linear combination of the $q$-derivative of the $O(1)$
equation (\ref{eq:mfRPA2 with Q2})
and the $O(p^2)$ equation (\ref{eq:p^2 EoCSM w Q2})
and reduce the number of independent equations, 
the system becomes underdetermined by one equation.
Therefore, we treat
%$q$-derivative of the $O(1)$ equation and the $O(p^2)$ equation
Eqs. (\ref{eq:mfRPA2 with Q2}) and (\ref{eq:p^2 EoCSM w Q2})
as independent equations 
and end up with the equations including $\partial_q \hat Q^{(1)}$, 
which implies that a subset of the equations of motion 
forms a differential equation for $\hat Q^{(1)}$.
This contrasts with the Villars equation of $O(p)$, which
is a differential equation for the state vector $|\phi(q)\rangle$.
%In the conventional ASCC theory, $\hat Q^{(1)}$ and $\omega^2$ are
%determined by the mfRPA equations which can be written in the form of a standard eigenvalue
%problem, $\bm M\bm Q=\omega^2 \bm Q$.
%When $\hat Q^{(2)}$ is included, the equation to determine $\hat Q^{(1)}$
%is no longer such an eigenvalue equation but an ODE.
%The determination of $\omega^2$ is discussed in Sec. 6.
%
Here,
one may wonder if %one can employ
the $O(p^3)$ expansion of Eq. (\ref{eq:TDVP}) can be used
to eliminate $D_q\hat Q^{(1)}$ from the equations of motion.
As shown in Appendix B,
the $O(p^3)$ equation 
%is much more complicated,involving
%the higher-order collective operators $\hat Q^{(3)}$ and $\hat Q^{(4)}$,
%the inverse mass paramter of the fourth order $B_4$.
%and the $q$-derivative of $\hat Q^{(2)}$.
%In order to close the set of equations, one has to ignore these contributions.
%What is worse, the $O(p^3)$ equation
involves $\partial_q \hat Q^{(2)}$.
One can eliminate $\partial_q \hat Q^{(1)}$ with the use of the $O(p^3)$
equation, but $\partial_q \hat Q^{(2)}$ comes in the set of equations of
motion instead.
Therefore, we shall employ the above set of four equations
when we include the second-order collective operator $\hat Q^{(2)}$.

%are involved
 
The collective operators above are written as
\begin{align}
 \hat
 Q^{(1)}&=\sum_{\alpha>\beta}\left[Q_{\alpha\beta}^{(1)}a_{\alpha}^\dagger
 a_\beta^\dagger
 +Q_{\alpha\beta}^{(1)*}a_{\beta} a_\alpha \right],\label{eq:Q1 in terms of aa}\\
 \hat
 Q^{(2)}&=i\sum_{\alpha>\beta}\left[Q_{\alpha\beta}^{(2)}a_{\alpha}^\dagger
 a_\beta^\dagger
 -Q_{\alpha\beta}^{(2)*}a_{\beta} a_\alpha \right],\\
 \hat P &=i\sum_{\alpha>\beta}\left[P_{\alpha\beta}a_{\alpha}^\dagger
 a_\beta^\dagger
 -P_{\alpha\beta}^{*}a_{\beta} a_\alpha \right].
 %\hat P_{\alpha\beta}&=\sum_{\alpha, \beta}Q_{\alpha\beta}a_{\alpha}^\dagger  a_\beta^dagger +h.c.\\
\end{align}
Here, we have omitted the index of the mode.
In this paper, we assume that
$Q_{\alpha\beta}^{(1)}$, $Q_{\alpha\beta}^{(2)}$, and $P_{\alpha\beta}$
are real.

%End of \section{ASCC theory}
%%%%%%%%%%%%%%%%%%%%%%%%%%%%%%%%%%%%%%%%%%%%%%%%%%%%%%%%%%%%%%%%%%%%%%%%%%%%%%%%%%%%%
\section{Non-uniqueness of the solutions to ATDHF/ASCC equations}

%In the previous section, we have seen that two of equations of motion
%() and () in the ASCC without $\hat Q^{(2)}$ coincide with 
%the Villars ATDHF equations, although $\hat P(q)$ is treated in
%different ways.
%
%In the ASCC theory, by treating the momentum operator $\hat P$
%as an unkown operator just as $\hat Q$
%and employing the $q$-derivative of the equation of motion
%of $O(1)$ in the adiabatic expansion as a fundamental equation independent
%of the $O(1)$ equation of motion,
%%and solving the set of three moving-frame equations,
%the state vectors and the collective operators
%are determined.
%The ASCC theory provides us with another approach to solve the Villars
%ATDHF equations rather than solving the differential equation for the state vector.
In the previous section, we have seen that
%two approaches:
%one is the conventional ASCC method with $\hat Q^{(2)}$ ignored.
%There, the collective operators are detemined by solving
%the moving-frame RPA equations, that is a standard eigenvalue problem. 
%The other is the ASCC equations including $\hat Q^{(2)}$.
%In this approach,
the derivative term  $D_q\hat Q^{(1)}$ is
involved in the ASCC equations with $\hat Q^{(2)}$, 
which implies that the fundamental equations contain
a differential equation for $\hat Q^{(1)}$. % in some way.
%
%We shall regard the ASCC equations mentioned above as a way to solve the Villars
% equation. Then, we find that there is a simpler and more directly
At this point, one may find that there is another approach to solve the Villars equations along this line.
That is to employ the $q$-derivative of the $O(1)$ equation of motion
(\ref{eq:dq moving-frame HF eq.}) in addition to the Villars equations.
In fact, this approach had been already mentioned in the previous work \cite{Sato2018}.
It may be regarded as the ASCC equations without the $O(p^2)$ equation.
In Sec. 3.1, we first consider these 
ASCC equations without the $O(p^2)$ equation
(\ref{eq:moving-frame HF}), (\ref{eq:moving-frame RPA1 wo Q2}),
 and (\ref{eq:dq moving-frame HF eq.}).
We show that the latter two equations (\ref{eq:moving-frame RPA1 wo Q2})
 and (\ref{eq:dq moving-frame HF eq.})
can be reduced to one ODE for $\hat Q^{(1)}(q)$ with respect to $q$.
Then, we show that, also in the case with $\hat Q^{(2)}$,
Eqs. (\ref{eq:mfRPA1 with Q2}), (\ref{eq:mfRPA2 with Q2}), and (\ref{eq:p^2 EoCSM w Q2}) are reduced to a similar ODE for $\hat Q^{(1)}$.
As mentioned in Sec. 1,
one of the difficulties in the ATDHF theories is the non-uniqueness of
the solution.
%the ATDHF works in 1970's-1980's encountered the numerical instability.
%
In Sec. 3.2, we analyze the uniqueness of the solution to the ODE for $\hat Q^{(1)}_\lambda$
when it is solved as an initial-value problem from
a potential equilibrium point where $\partial_qV=0$.
We show that the general solution around the equilibrium point can contain arbitrary constants
which are not determined by the  initial condition,
depending on the curvature of the collective potential and the mode of interest.
When the arbitrary constants are not determined by the initial
condition, additional conditions are required to determine the solution uniquely.
%by linearizing the ODE around the equilibrium point.
%We show that the uniqueness of the solution to the ODE is broken.
%irrespective of specific microscopic Hamiltonians.
%
In Sec. 3.3, we analyze the non-uniqueness of the solution to
the ODE in the case with $\hat Q^{(2)}$.
As the ODEs in the two cases are in the same form,
the conclusion on the non-uniqueness of the solution to
the ODE without $\hat Q^{(2)}$ obtained in Sec. 3.2
also holds for the case with $\hat Q^{(2)}$.
%with an appropriate replacement of constants in the ODEs.
The proof of the non-uniqueness by Mukherjee and Pal \cite{Mukherjee1981} applies only to the
three-level Lipkin model.
The proof given in this section applies to the general case regardless of
the specific microscopic Hamiltonian.

\subsection{ODE for the collective coordinate operator}

Here, we take the set of equations (\ref{eq:moving-frame HF}), (\ref{eq:moving-frame RPA1 wo Q2}),
 and (\ref{eq:dq moving-frame HF eq.}) as the equations of motion.
% This can be regarded as a reformulation of the Villars ATDHF equation
% and the ASCC equations without the $O(p^2)$ equation of motion.
% In this paper, we assume that $Q_{\alpha\beta}^{(1)}$, $Q_{\alpha\beta}^{(2)}$ and $P_{\alpha\beta}$ are real. 
We adopt the coordinate system with $B(q)\equiv 1$, and then
Eqs. (\ref{eq:moving-frame RPA1 wo Q2}) and (\ref{eq:dq moving-frame HF eq.})
can be written in the martix form as below.
\begin{align}
&
\begin{pmatrix}
\bm A- \bm B          & -\bm I\\ 
\partial_qV\bm D -\omega^2\bm I & \bm A+ \bm B  \\
%2\bm D^\prime_{}+\bm C^\prime & \bm 0 & \bm A +\bm B
\end{pmatrix} 
\begin{pmatrix}
 \bm Q^{(1)} \\ \bm P 
\end{pmatrix}
 =
\begin{pmatrix}
\bm 0 \\ 
 \partial_qV \partial_q \bm Q^{(1)} \\
% 2 \partial_qV \partial_q \bm Q^{(1)}
\end{pmatrix}.
 \label{eq:mfRPA eqs.wo Q2 in matrix form}
\end{align}
$I$ is the identity matrix. Although the arguments are omitted,
all the quantities but $\bm I$ and $\bm 0$ are dependent on $q$.
The difference from the RPA equation is the contributions from
$\partial_q\hat Q$,
\begin{align}
 \partial_q\hat Q^{(1)}
% =\partial_q\left[\sum_{\alpha,\beta} 
% Q_{\alpha\beta}^{(1)}a_\alpha^\dagger a_\beta^\dagger+
%Q_{\beta\alpha}^{(1)}a_\beta a_\alpha\right]
 =
\sum_{\alpha,\beta} \left[
 \partial_qQ_{\alpha\beta}^{(1)}a_\alpha^\dagger a_\beta^\dagger+
\partial_qQ_{\alpha\beta}^{(1)}a_\beta a_\alpha
+
%\sum_{\alpha,\beta} \left[
 Q_{\alpha\beta}^{(1)}\partial_q\left(a_\alpha^\dagger a_\beta^\dagger\right)
+Q_{\alpha\beta}^{(1)}\partial_q\left(a_\beta a_\alpha\right)\right]. 
\end{align}
$\bm D$ is the contribution from the 
$\partial_q\left(a_\alpha^\dagger a_\beta^\dagger\right)$ and 
$\partial_q\left(a_\beta a_\alpha\right)$ terms.
By substituting the first equation of Eq. (\ref{eq:mfRPA eqs.wo Q2 in matrix form}), $\bm P=(\bm A-\bm B)\bm Q$,
to the second one, one obtains

\begin{align}
&\partial_qV\frac{d}{dq}
  \bm Q^{(1)}_\lambda 
=    
   %\frac{1}{\partial_qV}
\left[\left(\bm A+ \bm B \right)\left(\bm A- \bm B \right)
 +   \partial_qV\bm D_{\rm} 
  -\omega^2_\lambda
  \right]   \bm Q^{(1)}_\lambda.
\label{eq:mfRPA ODF wo Q2}
\end{align}
The index of the mode $\lambda$ is explicitly shown in the above equation.
The modes are labeled such that $\omega_0^2 \leq \omega^2_1 \leq \dots
\leq \omega_{\lambda_M}^2$. Here, we have put $\lambda_M=N_M-1$, where
$N_M$ is the number of modes.
The equation (\ref{eq:mfRPA ODF wo Q2}) is an ODE for $\bm
Q^{(1)}_\lambda$,
and the $q$-derivative of $\bm Q^{(1)}_\lambda$
is denoted by $d\bm Q^{(1)}_\lambda/dq$, 
%is used as it is an ODE rather than a partial DE.
although it is denoted by $\partial_q\bm Q^{(1)}_\lambda$
to distinguish from its covariant derivative in the preceding sections.
%, but
%We have denoted the derivative of $\hat Q$
At a potential equilibrium point where $\partial_qV=0$, 
Eq. (\ref{eq:mfRPA ODF wo Q2}) reduces to the RPA equation,
\begin{align}
   \left[\left(\bm A+ \bm B \right)\left(\bm A- \bm B \right)
     -\omega^2_{\lambda}
  \right]   \bm Q^{(1)}_{\lambda}=\bm 0.
\end{align}
At non-equilibrium point with $\partial_qV \neq 0$, Eq. (\ref{eq:mfRPA ODF wo Q2}) can be rewritten
as
\begin{align}
& \frac{d}{dq}\bm Q^{(1)}_\lambda 
=    
   \frac{1}{\partial_qV}
   \left[\left(\bm A+ \bm B \right)\left(\bm A- \bm B \right)
   +   \partial_qV\bm D_{\rm}
     -\omega^2_\lambda
  \right]   \bm Q^{(1)}_\lambda,
\label{eq:mfRPA ODE wo Q2}
\end{align}
which is convenient for the analysis below.
With this form of the ODE for $\hat Q^{(1)}_\lambda$, one can see that
a potential equilibrium point is a singular point of the ODE
because there appears an indeterminate form of ``0/0'' on the right-hand
side for $\partial_qV=0$. 
The denominator $\partial_qV$ vanishes at a potential equilibrium, while
the numerator also vanishes due to the RPA equation.
%
%Here it is a good timing to remind the readers of the mode dependence
%of the eigenfrequency and the collective operators.
%We denote the eigenfrequency and the collective operators as
%$\omega_\lambda^2$ and $(\hat Q_\lambda, \hat P_\lambda)$ with the mode index $\lambda$.
As we shall see below, this singularity leads to the non-uniqueness of the solution to
the ODE.

Before moving on to detailed analysis of the ODE (\ref{eq:mfRPA ODE wo Q2}), 
we show that, also in the case with $\hat Q^{(2)}$ included,
the moving-frame equations (\ref{eq:mfRPA1 with Q2}), (\ref{eq:mfRPA2
with Q2}),
 and (\ref{eq:p^2 EoCSM w Q2}) are reduced to one 
differential equation for $\hat Q^{(1)}$.
%
%\subsection{ASCC equations with $\hat Q^{(2)}$}
%
Equations (\ref{eq:mfRPA1 with Q2})-(\ref{eq:p^2 EoCSM w Q2}) in the
matrix form  are given by
\begin{align}
&
\begin{pmatrix}
\bm A- \bm B          & -\bm I      & -\bm I\\ 
\partial_qV\bm D -\omega^2_{\lambda}\bm I & \bm A+ \bm B &  \bm 0  \\
2\partial_qV\bm D+\partial_qV\bm C_\lambda & \bm 0 & \bm A +\bm B
\end{pmatrix} 
\begin{pmatrix}
 \bm Q^{(1)}_\lambda \\ \bm P_\lambda \\ \partial_qV \bm Q^{(2)}_\lambda
\end{pmatrix}
 =
\begin{pmatrix}
\bm 0 \\ 
 \partial_qV \partial_q \bm Q^{(1)}_{\lambda} \\
 2 \partial_qV \partial_q \bm Q^{(1)}_{\lambda}
\end{pmatrix}
 \label{eq:mfRPA eqs. in matrix form}
\end{align}
$\bm C_\lambda$ is  the contribution from the curvature term 
$[[\hat H, \hat Q^{(1)}_\lambda], \hat
Q^{(1)}_\lambda]$.
Although it is non-linear with respect to 
$\hat Q^{(1)}$,
for the lowest mode $\lambda=0$, 
it can be linearized by substituting $\hat H_A =\partial_qV\hat Q^{(1)}_{\lambda=0}$, 
that follows from the moving-frame HF equation \cite{Matsuo2000}.
For $\lambda>0$, it can be linearized with
the calculated value at the previous step in the iterative procedure as
\begin{align}
[[\hat H, \hat Q^{(1)[\nu-1]}_\lambda], \hat Q^{(1)[\nu]}_\lambda], 
\end{align}
where the superscript $[\nu]$ indicates the $\nu-$th iteration step.
The third equation of Eq. (\ref{eq:mfRPA eqs. in matrix form}) is derived from  
Eq. (\ref{eq:p^2 EoCSM w Q2}) in the matrix form,
 \begin{align}
  \left( 2\bm D_{}+\bm C_\lambda \right)\bm Q^{(1)}_\lambda 
  +
\left(\bm A +\bm B\right) \bm Q^{(2)}_\lambda
 =
  2  \partial_q \bm Q^{(1)}_\lambda.
  \label{eq:p^2 EoCSM w Q2 in matrix}
 \end{align}
 We multiply Eq. (\ref{eq:p^2 EoCSM w Q2 in matrix}) by $\partial_qV$ and
  obtain the third equation in Eq. (\ref{eq:mfRPA eqs. in matrix form}).
As in the case without $\hat Q^{(2)}$,
it is easily seen that
Eq. (\ref{eq:mfRPA eqs. in matrix form}) can be reduced to
one differential equation for $\bm Q^{(1)}$
by taking a linear combination of the equations in Eq. (\ref{eq:mfRPA eqs. in matrix form})
and eliminating $\bm P_{\lambda}$ and $\bm Q^{(2)}_{\lambda}$. The ODE
  for $\bm Q^{(1)}_\lambda$
  is given by
\begin{align}
 \left[\left(\bm A+ \bm B \right)\left(\bm A- \bm B \right)
+3\partial_qV\bm D +\partial_qV\bm C_{\lambda} -\omega^2_{\lambda}
 \right]\bm Q^{(1)}_{\lambda}=3\partial_qV\partial_q \bm Q^{(1)}_{\lambda}
\label{eq:3dqVQ1}.
\end{align}
It coincides with the RPA equation at an equilibrium point $\partial_qV(q)=0$.
At non-equilibrium points, 
 \begin{align}
%  \partial_q \bm Q^{(1)}
%  &=\frac{1}{3}\left(\partial_qV\right)^{-1}
% \left[\left(\bm A+ \bm B \right)\left(\bm A- \bm B \right)
%+3\bm D_{}^\prime +\bm C^\prime -\omega^2
%  \right]\bm Q^{(1)}
%  \notag\\
\frac{d}{dq}\bm Q^{(1)}_{\lambda}  &=\frac{1}{3\partial_qV}
 \left[\left(\bm A+ \bm B \right)\left(\bm A- \bm B \right)
+3\partial_qV\bm D_{} +\partial_qV\bm C_{\lambda} -\omega^2_{\lambda}
  \right]\bm Q^{(1)}_{\lambda}.
%  \notag\\
%  & =\bm f(q, \bm Q^{(1)}, \omega^2(q))
\label{eq:dqQ1=f(q,Q1,omega2)}
 \end{align}
 %The difference from Eq. (\ref{eq:mfRPA ODE wo Q2}) is the numerical
% factor and the conti
Note that Eq. (\ref{eq:dqQ1=f(q,Q1,omega2)}) is in the same form as 
Eq. (\ref{eq:mfRPA ODE wo Q2}) aside from the numerical factors and the
contribution from the curvature term $\bm C_\lambda$.
A potential equilibrium point is a singular point with
the indeterminate form of ``0/0''.
% We have denoted the derivative of $\hat Q$ as  $\partial_q \bm Q^{(1)}$

\subsection{Non-uniqueness around equilibrium points}

In this subsection, we shall analyze  
the behavior of $\bm Q^{(1)}_\lambda(q)$ in the neighborhood of a potential equilibrium point,
where $\partial_qV(q)=0$. We set $q=0$ at the equilibrium point of interest, i.e., $\partial_qV(q=0)=0$.
%We only assume $q=0$ is an equilibrium point and do not put any assumption on the curvature,
%and thus our equilibrium point can be a (local) minimum, a maximum, or a saddle point. 
%we shall linearize the eqution of $\bm Q^{(1)}_\lambda$ around $q=0$.
We shall put
\begin{align}
\bm Q^{(1)}_\lambda(q)=\bm Q^{(1)}_\lambda(0)+\delta \bm Q^{(1)}_\lambda(q)
\label{eq:Q=Q+dQ}
\end{align}
and consider the solution around the equilibrium point.
Here, $\bm Q^{(1)}_\lambda(0)$ is the RPA solution,
%$\delta \bm Q^{(1)}_\lambda(q)$ is a small quantity
%In the neighborbood of $q=0$,
and $\delta \bm Q^{(1)}_\lambda(q)$ vanishes at $q=0$.
To simplify the notation, we shall put
\begin{align}
 \bm G_\lambda(q)=\left(\bm A+ \bm B \right)\left(\bm A- \bm B
 \right)-\omega^2_\lambda .
\end{align}
We shall linearize the ODE for $\bm Q_\lambda^{(1)}$ (\ref{eq:mfRPA ODE wo Q2})
in the neighborhood of the equilibrium point $q=0$, where
$q$ and  $\delta \bm Q^{(1)}_\lambda$ can be treated as small quantities.
We substitute Eq. (\ref{eq:Q=Q+dQ}) into Eq. (\ref{eq:mfRPA ODE wo Q2}) and
expand $\partial_qV(q), \bm G_\lambda(q)$, and  $\bm D(q)$ with respect to $q$. %By keeping the terms up to the first order, we obtain
Keeping the leading-order contribution, we obtain
\begin{align}
&\frac{d}{dq}
  \delta \bm Q^{(1)}_\lambda 
=   \frac{1}{\omega^2_0(0)}
% \left[\left(\bm A+ \bm B \right)\left(\bm A- \bm B \right)(0)-\omega^2_\lambda(0)\right]
\bm G_\lambda(0)
 \frac{\delta \bm Q^{(1)}_\lambda}{q}
 +\bm b_\lambda
 %+\bm c_\lambda q+\bm d_\lambda \delta \bm Q^{(1)}_\lambda
\end{align}
with
\begin{align}
 \bm b_\lambda=\left[\frac{1}{\omega^2_0(0)}\partial_q \bm
 G_{\lambda}(0)+\bm D(0) \right]\bm Q_{\lambda}^{(1)}(0) .
\end{align}
Here, $\omega^2_{\lambda=0}(0)=\partial_q^2V(0)$ is the curvature of the potential at the equilibrium point. 
%$\omega^2_{\lambda=0}(0)=\partial_q^2V(0)$.
%The above equation can be solved by diagonalizing %

We shall diagonalize
$\bm G_\lambda(0)=(\bm A+\bm B)(\bm A -\bm B)(0)-\omega^2_\lambda(0)$.
Let $\bm U_0$ be
\begin{align}
 \bm U_0=\left(
\bm Q_0^{(1)}(0),\bm Q_1^{(1)}(0),\cdots, \bm Q_{\lambda_M}^{(1)}(0)
 \right)
\end{align}
with the RPA solutions $\bm Q_\lambda^{(1)}(0) \,(\lambda=0,\cdots, \lambda_M)$.
Then, $\bm G_\lambda(0)$ is diagonalized as below.
\begin{align}
\bm U^{-1}_0 \bm G_\lambda (0)\bm U_0
 ={\rm diag}
 \left(\omega_0^2(0)-\omega^2_\lambda(0),
%\omega_1^2(0)-\omega^2_\lambda(0),
\cdots, \omega_{\lambda_M}^2(0)-\omega^2_\lambda(0)
 \right) .
\end{align}
With the transformation $\bm z_\lambda(q)=\bm U^{-1}_0\delta \bm Q^{(1)}_\lambda(q)$,
we obtain the differential equation for $\bm z_\lambda$,
\begin{align}
\frac{d}{dq}  \bm z_\lambda 
 =&\frac{1}{\omega_0^2(0)}{\rm diag}\left(\omega_0^2(0)-\omega_\lambda^2(0), 
\omega_1^2(0)-\omega_\lambda^2(0), \cdots
 \right)   \bm z_\lambda +\bm U^{-1}_0\bm b_\lambda
%+\bm \gamma_\lambda q
%+\bm \kappa_{\lambda}\bm z_{\lambda}
\notag\\
 =&
%\frac{1}{3\partial_q^2V(0)}\bm G_\lambda(0)
 {\rm diag}\left(
 \eta_{\lambda 0},
 \eta_{\lambda 1}
 \cdots,
 \eta_{\lambda \lambda_M}
 \right)
 \frac{\bm z_\lambda }{q}
+\bm \beta_\lambda ,
\end{align}
with $\bm \beta_\lambda=U^{-1}_0\bm b_\lambda$.
Here, we have put
\begin{align}
\eta_{\lambda i}=  \frac{\omega^2_i(0)-\omega_\lambda^2(0)}{\omega_0^2(0)}.
\end{align}
$\eta_{\lambda i}$ plays a key role in the analysis below.
The ODE for the $i$-th component of $\bm z_\lambda$ is given by
\begin{align}
\frac{d}{dq} z_{\lambda i}  
=\eta_{\lambda i}\frac{z_{\lambda i}  }{q}+\beta_{\lambda i},  
\label{eq:d(dQ1)/dq near q=0}
\end{align}
and its general solution is given by
\begin{align}
 z_{\lambda i}  =
 \begin{cases}
  \frac{\beta_{\lambda i}  }{1-\eta_{\lambda i}  }q
  +^\forall c_{\lambda i}q^{\eta_{\lambda i} }
  \,\,\,(\eta_{\lambda i}\neq 1 ) \\
%%%%%%
  \beta_{\lambda i} q\ln|q| +^\forall c_{\lambda i}q
  \,\,\,(\eta_{\lambda i}=1 ) 
 \end{cases} .
\label{eq:z_lambdai for Q1}
\end{align}
For arbitrary $c_{\lambda i}$,
Eq. (\ref{eq:z_lambdai for Q1}) satisfies Eq. (\ref{eq:d(dQ1)/dq near q=0}).
However, $z_{\lambda i}(q)$ must satisfy the initial condition
\begin{align}
z_{\lambda i}(q=0)  =0. 
\label{eq:z(q=0)=0}
\end{align}
For $\eta_{\lambda i} \leq 0$, 
the initial condition (\ref{eq:z(q=0)=0}) requires $c_{\lambda i}=0$.
On the other hand, for $\eta_{\lambda i} > 0$,
the initial condition (\ref{eq:z(q=0)=0}) is satisfied 
for arbitrary $c_{\lambda i}$, and the solution is not unique.
The sign of $\eta_{\lambda i}$ depends on the $\omega_i^2 \gtreqless \omega_\lambda^2$
and $\omega_0^2(0)$, which is the curvature of the collective potential along the collective path.
While $\omega_0^2(0)>0$ at a potential minimum, 
$\omega_0^2(0)<0$ at a saddle point or a maximum (Here, we assume that there is no zero mode).
As $z_\lambda(q)$ is related to $\bm Q_{\lambda}^{(1)}(q)$ by
\begin{align}
\bm Q^{(1)}_\lambda(q)=\bm Q^{(1)}_\lambda (0)
+\sum_i z_{\lambda i}(q) \bm Q^{(1)}_i (0),
\end{align}
the arbitrariness of $c_{\lambda i}$ implies that
the $\bm Q^{(1)}_i (0)$ component satisfying $\eta_{\lambda i}>0$
can be arbitrarily mixed in the the solution for $\bm Q^{(1)}_\lambda (0)$ of the
mode of interest.
This arbitrary mixing may cause numerical instability.

We shall see which modes mix in the solution at a potential minimum.
At a minimum, where $\omega_0^2(0)>0$, 
%\begin{align}
% \eta_{\lambda i} \geq  \,\,\, 0 \Leftrightarrow
 %\end{align}
\begin{align}
% \eta_{\lambda i}\gtreqless 0, \,\,\,\,\,  \left( i\gtreqless \lambda  \right)
 \eta_{\lambda i} > 0 \,\, \Leftrightarrow \,  \omega_i^2(0) >\omega_\lambda^{2}(0)  .
\end{align}
The components of the modes higher than the mode of interest $\lambda$ 
can be arbitrarily mixed in the solution. 
At a saddle point or a maximum, where $\omega_0^2(0)>0$,
\begin{align}
% \eta_{\lambda i}\gtreqless 0, \,\,\,\,\,  \left( i\gtreqless \lambda  \right)
 \eta_{\lambda i} > 0 \,\, \Leftrightarrow \,  \omega_i^2(0) <\omega_\lambda^{2}(0)  .
\end{align}
In turn, the components of the lower modes can be arbitrarily mixed in the solution. 
We shall consider the solution for the lowest mode. (We regard the lowest mode as the most collective one.)
When we solve the ODE from a potential minimum, 
the higher modes can mix in the solution, and thus the numerical computation can be
unstable.
When we solve the ODE from a saddle point, there is no mode that is
lower than the collective mode, so the numerical computation is stable.
These behaviors are consistent with the past ATDHF calculations \cite{Goeke1981,Goeke1983a, Goeke1983b}.
The uniqueness of the solution obtained by solving the ODE from a saddle
point is important for consideration on the uniqueness of the collective path.
In practical applications, it is demanding to find a saddle point
in a large-dimensional space,
so it is required to solve the ODE from a potential minimum.
In that case, to determine the collective path uniquely, one has to fix the
degrees of freedom of $c_{\lambda i}$ and choose one solution.
The collective path to choose is 
the one that one would obtain if one could find a saddle point on the
path and solve the ODE from it.

%%%%%%%%%%%%%%%%%%%%%%%%%%%%%%%%%%%%%%%%%%%%%%%%%%%%%%%%%%%%%%%%%%

\subsection{Non-uniqueness of the solution in the case with  $\bm Q^{(2)}$}

We shall consider the case of the ASCC theory with $\hat Q^{(2)}_\lambda$.
Similarly to the case without $\hat Q^{(2)}_\lambda$ in the previous subsection,
we can analyze the solution to Eq. (\ref{eq:dqQ1=f(q,Q1,omega2)}) in the
neighborhood of an equilibrium point.
By substituting 
$\bm Q^{(1)}_\lambda(q)=\bm Q^{(1)}_\lambda(0)+\delta \bm Q^{(1)}_\lambda(q)$
into Eq. (\ref{eq:dqQ1=f(q,Q1,omega2)}),
we obtain
\begin{align}
&\frac{d}{dq} \delta \bm Q^{(1)}_\lambda 
 =
\frac{1}{3\partial_q^2V(0)}\bm G_\lambda(0)
 \frac{\delta \bm Q^{(1)}_\lambda }{q}
+\bm b_\lambda^\prime
\end{align}
with
\begin{align}
 \bm b_\lambda^\prime
 = 
 \left(
 \frac{ \partial_q\bm G_{\lambda}(0)}{3\partial_q^2V(0)}
+
 \bm D_{\rm}(0) +\frac{1}{3}\bm C_\lambda(0) 
 \right)
 \bm Q^{(1)}_\lambda(0).
\end{align}
With the transformation $\bm z_\lambda(q)=\bm U^{-1}_0\delta \bm Q^{(1)}_\lambda(q)$, 
we obtain
\begin{align}
\frac{d}{dq} z_{\lambda i}  
=\eta_{\lambda i}^\prime\frac{z_{\lambda i}  }{q}+\beta_{\lambda i}^\prime  
%\label{eq:d(dQ1)/dq near q=0}
\end{align}
with
\begin{align}
 \eta_{\lambda i}^\prime= \frac{1}{3}\eta_{\lambda i}
 = \frac{\omega^2_i-\omega_\lambda^2}{3\omega_0^2}
\end{align}
and $\bm \beta^\prime_\lambda=\bm U^{-1}_0 \bm b^\prime_\lambda$.
The general solution is given by
\begin{align}
 z_{\lambda i}  =
 \begin{cases}
  \frac{\beta_{\lambda i}^\prime  }{1-\eta_{\lambda i}^\prime  }q
  +^\forall c_{\lambda i}q^{\eta_{\lambda i}^\prime }
  \,\,\,(\eta_{\lambda i}^\prime\neq 1 ) \\
%%%%%%
  \beta_{\lambda i}^\prime q\ln|q| +^\forall c_{\lambda i}q
  \,\,\,(\eta_{\lambda i}^\prime=1 ) 
 \end{cases}.
%\label{eq:z_lambdai for Q1}
\end{align}
The analysis in the previous subsection applies
to this case with the replacement
$\eta_{\lambda i} \rightarrow \eta_{\lambda i}^\prime$.
Since $\eta_{\lambda i}$ and $\eta_{\lambda i}^\prime$ have the same
sign, the same conclusion on the uniqueness/non-uniqueness of the solution
holds here as in the case without $\hat Q^{(2)}$. 

% End of Sec.3
%%%%%%%%%%%%%%%%%%%%%%%%%%%%%%%%%%%%%%%%%%%%%%%%%%%%%%%%%%%%%%%%%%%%%%%%%%%%%%%%%%%%%%%%%%%%%%
\section{ODE for the dual vector $\bm Q^{(L)}_\lambda(q)$}

In this section, we introduce the vectors $\{\bm Q^{(L)}_\lambda\}$ dual
to $\{\bm Q^{(1)}_\lambda\}$.
It may be useful not only for the analysis of the uniqueness of the solution
but also for the numerical calculation as shown in paper (II).

\subsection{Definition of $\bm Q^{(L)}_\lambda(q)$}

We shall consider the matrix whose columns are
the solutions to the moving-frame RPA equation $\{\bm Q^{(1)}_\lambda(q)\}$, 
\begin{align}
 \bm U(q)=
\left(
 \bm Q^{(1)}_{\lambda=0}(q) , \dots,  \bm Q^{(1)}_{\lambda_M}(q) 
\right).
\end{align}
%Here, we have put $\lambda_M=N_M-1$.
We assume that this matrix is invertible for $^\forall q$, that is,
$\{\bm Q^{(1)}_\lambda(q)\}$ are linearly independent.
We define $\bm Q^{(L)}_\lambda(q)$ by
 \begin{align}
  \bm U^{-1}(q)=\left[
\bm Q^{(L)}_{\lambda=0}(q), \dots, \bm Q^{(L)}_{\lambda_M}(q)
  \right]^T ,
 \end{align}
that implies
  \begin{align}
   \bm Q^{(L)}_\lambda(q)\cdot \bm Q^{(1)}_{\lambda^\prime }(q)=\delta_{\lambda \lambda^\prime}.
\label{eq:(QL,Q1)}
  \end{align}
At equilibrium points, 
$\bm Q^{(L)}_i(0)$ is a left eigenvector of $\bm G_\lambda(0)$.
For the RPA solutions of the collective operators, %$(\bm Q^{(1)}_\lambda(0), \bm P_\lambda(0))$, 
\begin{align}
 \bm P_\lambda(0)\cdot \bm Q^{(1)}_{\lambda^\prime }(0)=\frac{1}{2}\delta_{\lambda \lambda^\prime},
\end{align}
and then we have
\begin{align}
 \bm Q_\lambda^{(L)}(0)=2\bm P_\lambda(0).
\end{align}
With $\bm U(q)$, Eq. (\ref{eq:mfRPA ODF wo Q2}) can be written collectively as
\begin{align}
 \bm H(q)\bm U(q)
 -\bm U(q)\bm \Lambda(q) =\partial_qV\partial_q\bm U
\label{eq:HU-UL=dqVdqU}
\end{align}
with
\begin{align}
 \bm H&=(\bm A+ \bm B)(\bm A- \bm B) +\partial_qV\bm D,\\
 \bm \Lambda &=\text{diag}\left(
 \omega^2_0(q), \dots, \omega^2_{\lambda_M}(q)
 \right).
\end{align}
By multiplying Eq. (\ref{eq:HU-UL=dqVdqU})
by $\bm U^{-1}(q)$ from the left and $\bm U^{-1}(q)$ from the right, 
we obtain
\begin{align}
\bm U^{-1}
 \bm H(q)
 -\bm \Lambda(q)\bm U^{-1} =\partial_qV
\bm U^{-1}
 \partial_q\bm U \bm U^{-1}
\label{eq:dqV Uinv dqU Uinv}.
\end{align}
By differentiating 
\begin{align}
 \bm U^{-1}(q) \bm U(q) =1
\end{align}
with respect to $q$, we  obtain
\begin{align}
% \partial_q \bm U^{-1}(q) \bm U(q)
%+\bm U^{-1}(q) \partial_q\bm U(q)
% =0,\notag\\
%\Leftrightarrow \,\,\,
 \bm U^{-1}(q) \partial_q\bm U(q)
\bm U^{-1}(q)
 =
-\partial_q \bm U^{-1}(q). 
\label{eq:dqUinv=-Uinv dqU Uinv}
\end{align}
We substitute Eq. (\ref{eq:dqUinv=-Uinv dqU Uinv}) into Eq. (\ref{eq:dqV
Uinv dqU Uinv})
and obtain
 \begin{align}
  \partial_qV\partial_q\bm U^{-1}
  =
\bm \Lambda(q)\bm U^{-1}
-
 \bm U^{-1}
 \bm H(q)
\label{eq:dqVdqUinv=LUinv-UinvH}.
 \end{align}
 The transposition of Eq. (\ref{eq:dqVdqUinv=LUinv-UinvH}),
 \begin{align}
  \partial_qV
\left[
  \partial_q\bm U^{-1}\right]^T
  =
 \left[\bm U^{-1}\right]^T
\bm \Lambda(q)
-
 \bm H^T(q)
 \left[
  \bm U^{-1}\right]^T,
%\label{eq:dqVdqUinv=LUinv-UinvH}
 \end{align}
 leads to the ODE for $\bm Q^{(L)}_{\lambda}(q)$
\begin{align}
 \partial_qV\partial_q\bm Q^{(L)}_{\lambda}(q)
= \left[
\omega_\lambda^2(q)-(\bm A +\bm B)(\bm A -\bm B)-\partial_qV\bm D
 \right]^T \bm Q^{(L)}_{\lambda}(q) .\label{eq:QL ODE wo Q2}
\end{align}

\subsection{Non-uniqueness of the solution for $\bm Q^{(L)}_\lambda$}

In this subsection, we consider the case without $\hat Q^{(2)}$.
The extension including $\hat Q^{(2)}$ is straightforward.
For $\partial_qV(q)\neq 0$, 
the ODE for $\bm Q^{(L)}_\lambda$ (\ref{eq:QL ODE wo Q2}) can be written as
\begin{align}
 \partial_q\bm Q^{(L)}_\lambda(q)
&=-\frac{1}{\partial_qV}
\left[
\left(\bm A+ \bm B \right)\left(\bm A- \bm B \right)+\partial_qV\bm D
-\omega^2_\lambda(q)\right]^T\bm Q^{(L)}_\lambda(q)
\notag\\
=&-\frac{1}{\partial_qV}\bm G^T_\lambda(q)\bm Q^{(L)}_\lambda(q)
-\partial_qV\bm D^T\bm Q^{(L)}_\lambda(q) .
\end{align}
Similarly to the case of $\bm Q^{(1)}_\lambda$,
we can analyze the solution around an equilibrium point
by putting
$\bm Q^{(L)}_\lambda(q)=\bm Q^{(L)}_\lambda(0)+\delta  \bm Q^{(L)}_\lambda(q)$
and linearizing the ODE %(\ref{eq:QL ODE wo Q2})
around $q=0$.
The ODE for $\delta  \bm Q^{(L)}_\lambda(q)$ is given by
\begin{align}
&\frac{d}{dq}
 \delta  \bm Q^{(L)}_\lambda 
 =    
 -  \frac{1}{\partial_q^2V(0)}
\bm G^T_\lambda (0) 
\frac{ \delta  \bm Q^{(L)}_\lambda }{q}-\bm b^{(L)}_\lambda
\label{eq:dqQL}
\end{align}
with
\begin{align}
\bm b^{(L)}_\lambda= 
\left[\frac{1}{\omega^2_0(0)}\partial_q \bm G_{\lambda}^T(0)+\bm D^T(0)
 \right]\bm Q_{\lambda}^{(L)}(0) .
\end{align}
By multiplying Eq. (\ref{eq:dqQL}) by
$\bm U^T(0)=(\bm Q^{(1)}_{0}(0),\dots, \bm Q^{(1)}_{\lambda_M}(0))^T$
from the left,
%\begin{align}
%&\frac{d}{dq}
%U^T(0) \delta  \bm Q^{(L)}_\lambda 
% =    
% -  \frac{1}{\partial_q^2V(0)}
%U^T(0)\bm G^T_\lambda (0) 
%[U^T(0)]^{-1}
%[U^T(0)]
%\frac{ \delta  \bm Q^{(L)}_\lambda }{q}-\bm \beta^{(L)}_\lambda
%\notag\\
%\end{align}
%
we obtain the ODE for $\bm z^{(L)}_\lambda=\bm U^T(0)\delta  \bm Q^{(L)}_\lambda$,
\begin{align}
\frac{d}{dq} \bm z^{(L)}_\lambda 
 =&     -  \frac{1}{\partial_q^2V(0)}
\left[\bm U^{-1}(0)\bm G (0)\bm U(0)\right]^T
\frac{ \bm z^{(L)}_\lambda }{q}-\bm \beta^{(L)}_\lambda
\notag\\
=&       \frac{1}{\partial_q^2V(0)}
\text{diag}
\left(
\omega^2_\lambda(0)-\omega^2_0(0), \dots, 
\omega^2_\lambda(0)-\omega^2_{\lambda_M}(0)
\right)
\frac{ \bm z^{(L)}_\lambda }{q}-\bm \beta^{(L)}_\lambda
\end{align}
with
\begin{align} 
\bm \beta^{(L)}_\lambda=\bm U^T(0)\bm b^{(L)}_\lambda . 
\end{align}
The initial condition is $\bm z^{(L)}(q=0)=\bm 0$.
The ODE for the $i$-th component is given by
\begin{align}
 \frac{d}{dq}z^{(L)}_{\lambda i}
=-\eta_{\lambda i}
\frac{
z^{(L)}_{\lambda i}}{q}-\beta^{(L)}_{\lambda i}.
\end{align}
The general solution is given by
\begin{align}
z_{\lambda i}^{(L)}
  =\begin{cases}
\frac{-\beta_{\lambda i}^{(L)}}{1+\eta_{\lambda i}}q+^\forall c_{\lambda
    i}q^{-\eta_{\lambda i}} \,\,\,(\eta_{\lambda i}\neq -1)
    \\
\\  
    -\beta^{(L)}_{\lambda i}q\ln|q|  
    +^\forall c_{\lambda  i}q \,\,\,(\eta_{\lambda i}= -1)
   \end{cases}.
\end{align}
One can easily see that, compared with the case of $\hat Q^{(1)}$,
the stable and unstable modes are interchanged. 
For $\eta_{\lambda i} \geq 0$, $c_{\lambda  i }=0$ follows from the
initial condition.
For $\eta_{\lambda i} <0$, $c_{\lambda  i }$ remains arbitrary. 
Around a potential minimum, the lowest-mode solution $\bm Q^{(L)}_{\lambda=0}(q)$
is unique.

%End of Sec. 4
%%%%%%%%%%%%%%%%%%%%%%%%%%%%%%%%%%%%%%%%%%%%%%%%%%%%%%%%%%%%%%%%%%%%%%%%%%%%%%%%%%%%%%
\section{Solution at the first step $q=\delta q$}

%In the ASCC theory, the collective path is determined by solving the
%moving-frame HF\&RPA equations.
In Sec. 3, we have seen that the solution to the ODE for
the lowest-mode $\hat Q^{(1)}_{\lambda=0}$
is not unique in the neighborhood of a potential minimum.
In the ASCC theory, the solutions to HF and RPA equations are used for
a staring point of the ASCC calculation.
As the HF equilibrium point is a local minimum of the collective potential,
$\bm Q^{(1)}_{\lambda=0}(q)$ contains arbitrary constants
that can not be determined by the initial condition, that is, the RPA
solution $\bm Q^{(1)}_{\lambda=0}(0)$. 
When the ODE for $\bm Q^{(1)}_{\lambda=0}(q)$ is integrated 
by one step from $q=0$ to $q=\delta q$,
one needs to solve the moving-frame HF equation and the ODE for $\bm
Q^{(1)}_{\lambda=0}(q)$ iteratively to obtain a self-consistent solution.
Due to the arbitrariness of the constants $\{c_{\lambda i}\}$, the numerical
computation can be unstable.
In fact, the author applied this theory to the three-level Lipkin model \cite{Li1970}
with the backward Euler method for the integration of the ODE
and observed that the computation did not converge.

To determine the solution uniquely, additional conditions are required
to specify the values of the arbitrary constants $\{c_{\lambda i}\}$.
Then, how can one solve the ODE with these additional conditions taken into
account?
We propose a simple prescription here.
When one attempts to obtain $\bm Q^{(1)}_\lambda(\delta q)$ directly,
the arbitrariness of $c_{\lambda i}$ may prevent the computation from convergence.
If that is the case, one can compute 
the coefficient of the first-order term in $z_{\lambda i}(q)$,
$\beta_{\lambda i}/(1-\eta_{\lambda i})$ in Eq. (\ref{eq:z_lambdai for Q1}), instead of $\bm Q^{(1)}_\lambda(\delta q)$ itself.
This corresponds to the first-order term in the Taylor expansion of $\bm
Q^{(1)}_\lambda(\delta q)$.
If necessary, the contribution from the $c_{\lambda i}$ terms can be
added to the first-order term.

To simplify the notation, we shall write the Taylor expansion of $\bm
Q^{(1)}_\lambda$ around $q=0$ as below.
\begin{align}
 \bm Q^{(1)}_{\lambda}(\delta q)=\sum_{k=0}^{\infty}\frac{\delta q^k}{k!} \bm Q^{(1)}_{\lambda,k}(0).
\end{align}
$\bm Q^{(1)}_{\lambda,k=0}(0)=\bm Q^{(1)}_{\lambda}(0)$ is the RPA solution.
By substituting this into
the ODE (\ref{eq:mfRPA ODF wo Q2})
and comparing the $O(1)$ terms on both sides of the equation, we obtain the RPA equation,
\begin{align}
 \bm G_\lambda (0) \bm Q^{(1)}_\lambda(0)=\bm 0.
\end{align}
Similarly,
from the $O(\delta q)$ terms we obtain $\bm Q^{(1)}_{\lambda,k=1}(0)$ in
the case without $\hat Q^{(2)}$,
%\begin{align}
%\omega_0^2(0)\bm Q^{(1)}_{\lambda,k=1}(0)
%=
%\bm G_\lambda(0)\bm Q^{(1)}_{\lambda,k=1}(0)
%+\partial_q\bm G_\lambda(0)\bm Q^{(1)}_{\lambda,k=0}(0)
%+\omega_0^2(0)\bm D(0)\bm Q^{(1)}_{\lambda,k=0}(0), 
%\end{align}
%from which we obtain $\bm Q^{(1)}_{\lambda,k=1}(0)$
%in the case without $\hat Q^{(2)}_\lambda$
%as shown below.
\begin{align}
\bm Q^{(1)}_{\lambda,k=1}(0)
=
-\left[\bm G_\lambda(0)-\omega_0^2(0) \right]^{-1}
\left[
\partial_q\bm G_\lambda(0)+\omega_0^2(0)\bm D(0)
\right]\bm Q^{(1)}_{\lambda,k=0}(0).
\end{align}
In the case with $\hat Q^{(2)}_\lambda$ included, from
Eq. (\ref{eq:3dqVQ1})
we obtain
\begin{align}
&\bm Q^{(1)}_{\lambda,k=1}(0)\notag\\
=&
-\left[\frac{1}{3}\bm G_\lambda(0)-\omega_0^2(0) \right]^{-1}
\left[
\frac{1}{3}\partial_q\bm G_\lambda(0)+\omega_0^2(0)\bm D(0)
+\frac{1}{3}\bm C_\lambda(0)
\right]\bm Q^{(1)}_{\lambda,k=0}(0).
\end{align}
Note that $\partial_q\bm G_{\lambda}(0)$ is involved in the right-hand side.
It can be evaluated with the finite difference
$[\bm G_{\lambda}(\delta q)-\bm G_{\lambda}(0)]/\delta q$,
which requires the evaluation of
$\omega_\lambda^2(\delta q)$ in $\bm G_{\lambda}(\delta q)$.
The next section is devoted to how to evaluate $\omega_\lambda^2(q\neq 0)$.

%For the dual ODE, 
Similarly, we substitute the Taylor expansion of $\bm Q^{(L)}_\lambda(q)$,
\begin{align}
\bm Q^{(L)}_{\lambda}(\delta q)=\sum_{k=0}^\infty \frac{1}{k!}\bm Q^{(L)}_{\lambda,k}(0)\delta q^k,
\end{align}
into Eq. (\ref{eq:QL ODE wo Q2}).
From the $O(1)$ expansion, we obtain the dual RPA equation,
\begin{align}
 \bm G_\lambda^T (0) \bm Q^{(L)}_{\lambda, k=0}(0)=\bm 0.
\end{align}
%
%\begin{align}
%\omega_0^2(0)\bm Q^{(L)}_{\lambda,k=1}(0)
%=
%-\bm G^T_\lambda(0)\bm Q^{(L)}_{\lambda,k=1}(0)
%-\partial_q\bm G^T_\lambda(0)\bm Q^{(L)}_{\lambda,k=0}(0)
%-\omega_0^2(0)\bm D^T(0)\bm Q^{(L)}_{\lambda,k=0}(0) 
%\end{align}
From the $O(\delta q)$ expansion, we obtain
\begin{align}
\bm Q^{(L)}_{\lambda,k=1}(0)
=
-\left[\bm G^T_\lambda(0)+\omega_0^2(0) \right]^{-1}
\left[
\partial_q\bm G^T_\lambda(0)+\omega_0^2(0)\bm D^T(0)
\right]\bm Q^{(L)}_{\lambda,k=0}(0)
\end{align}
in the case without $\hat Q^{(2)}_\lambda$.

Thus, one can obtain the first-order solution.
To determine the solution uniquely, one has to determine the arbitrary
constants $c_{\lambda i}$.
Yamamura et al claims that the solution is unique if the canonicity
condition
is taken into account \cite{Yamamura1984}.
In this paper, however, we take a different stance as follows.
If $\{\bm Q^{(1)}_\lambda\}$ are linearly independent around the
potential equilibrium point, one can take
the dual basis $\{\bm Q^{(L)}_\lambda\}$,
which satisfies Eq. (\ref{eq:(QL,Q1)}).
This provides with the conditions for $\{c_{\lambda i}\}$ and  $\{c^{(L)}_{\lambda i}\}$.
For example, in the simplest two-dimensional case, 
$\bm Q_{0}^{(1)}(q)$ contains one arbitrary constant $c_{01}$ in the
vicinity of a potential minimum, while $\bm Q_{0}^{(L)}(q)$ is unique.
The condition $\bm Q_{0}^{(L)}(q)\cdot \bm Q_{0}^{(1)}(q)=1$
removes the arbitrariness of $c_{01}$.

Note that $c_{\lambda i}$ is the coefficient of the $q^{\eta_{\lambda
i}}$ term, and that $\eta_{\lambda i}$ is not an integer except in
special cases.
In Ref. \cite{Yamamura1984b}, Yamamura et al applied the ATDHF theory to
the coupled Lipkin model, assuming that the canonical variables
$(q^\sigma, p_\sigma)$
can be expanded in integral powers of the collective coordinate $Q$ as 
\begin{align}
 q^{\sigma}(Q)=\sum_{n=0}q_n^\sigma Q^{2n+1},\,\,\,\,\,\,\,
 p_{\sigma}(Q)=\sum_{n=0}p^n_\sigma Q^{2n}.
\end{align}
This assumption corresponds to setting $c_{\lambda i}=0$ in our case.
The choice of $c_{\lambda i}=0$ may be justified by considering
the $q$-dependence of $\bm Q^{(L)}_\lambda$ and $\bm Q^{(1)}_{\lambda^\prime}$
in Eq. (\ref{eq:(QL,Q1)}).
%
%although 
%
In the case without $\hat Q^{(2)}$, another possible prescription to
determine  $\hat Q^{(1)}_\lambda(\delta q)$ may be to employ
the conventional ASCC equations for $q=\delta q$.
In paper (II), we solve the ODE for $\hat Q^{(1)}_\lambda$
with the three-level Lipkin model assuming $c_{\lambda i}=0$.
The prescription to determine $\bm Q^{(1)}_\lambda(\delta q)$ with the
conventional ASCC equations is also examined.

% End of Sec. 5
%%%%%%%%%%%%%%%%%%%%%%%%%%%%%%%%%%%%%%%%%%%%%%%%%%%%%%%%%%%%%%%%%%%%%%%%%%%%%%%%%%%%%%%%%%

\section{Determination of the eigenfrequency squared $\omega^2_\lambda$}

In the conventional ASCC theory, the two of the equations of motion are given by the moving-frame (Q)RPA equations.
They can be reduced to one equation for $\bm Q^{(1)}_\lambda$ in the matrix form as follows.
\begin{align}
\left[\left(\bm A+ \bm B \right)\left(\bm A- \bm B \right)-\frac{1}{2}\partial_qV\bm C_\lambda-\omega^2_\lambda\right]   \bm Q^{(1)}_\lambda
=0.
\label{eq:mfRPA for Q}
\end{align}
This can be solved as a standard matrix eigenvalue problem, whose eigenvalue is $\omega^2_\lambda(q)$.
%Here, $BC$ is the eigenfrequency,
%
On the other hand, in our approach,
the equation of motion in which $\omega^2_\lambda(q)$ is involved is 
the ODE for $\hat Q^{(1)}$, which is not of the form
of the standard matrix eigenvalue problem except at potential equilibrium points.
Therefore, it is no trivial how to determine $\omega^2_\lambda$ for $\partial_qV\neq 0$.

In the conventional ASCC theory, 
%the moving-frame RPA equaitons are of the form of the standard matrix eigenvalue problem,
%the eigenfrequancies can be determined just as in the RPA equations. 
the collective-coordinate operator $\bm Q_\lambda(q)$
is obtained as the eigenvector of the moving-frame RPA equations (\ref{eq:mfRPA for Q}). 
The normalization of the collective coordinate and momentum operators
are determined by the canonical-variable condition,
\begin{align}
\langle \phi(q)|[\hat Q,\hat P] |\phi(q)\rangle=i \Leftrightarrow 
\,\,\, \bm Q_\lambda(q)\cdot \bm P_\lambda(q)=\frac{1}{2},
\label{eq:CVC [Q,P]=1}
\end{align}
%By substituting the first equation of  
%this
which can be rewritten as
\begin{align}
\bm Q_\lambda(q) (\bm A-\bm B) \bm Q_\lambda(q)=\frac{1}{2}.
\label{eq:CVC 2Q(A-B)Q=1}
\end{align}
Here, we have used Eq. (\ref{eq:mfRPA eqs.wo Q2 in matrix form}).

In our ATDHF/ASCC approach,
the canonical-variable condition (\ref{eq:CVC [Q,P]=1}) plays a different role.
Here, the collective coordinate operator $\bm Q^{(1)}_\lambda(q)$ is
determined by solving the ODE
(\ref{eq:mfRPA ODE wo Q2}). Once the normalization of $\bm
Q^{(1)}_\lambda(q=0)$ is determined at the initial point by Eq. (\ref{eq:CVC 2Q(A-B)Q=1}),
%solving the RPA equation,
the normalization at non-equilibrium point $(q \gtrless 0)$ is
automatically determined by Eq. (\ref{eq:mfRPA ODE wo Q2}).
In this approach, the canonical-variable condition (\ref{eq:CVC [Q,P]=1}) or (\ref{eq:CVC 2Q(A-B)Q=1}) is no longer 
the condition to determine the normalization of the collective operators at non-equilibrium points. It can be regarded as the condition to determine the eigenfrequency $\omega_\lambda^2(q)$. 
% rather than the normalization of the collective operators.
However, as we shall see below, it is not so trivial as one might
naively expect
how to determine $\omega^2_\lambda$ from Eq. (\ref{eq:mfRPA ODE wo Q2})
and the condition (\ref{eq:CVC 2Q(A-B)Q=1}). 

Suppose that we have solved the ODE up to $q=q_0-\delta q$ and intend to solve the equation at $q=q_0$. With the backward Euler formula,
$\bm Q^{(1)}_\lambda(q_0)$ is given by
\begin{align}
  \bm Q^{(1)}_\lambda(q_0)%\notag\\
  =&\left\{1-\frac{\delta q}{ \partial_qV(q_0)}
\left[(\bm A+\bm B)(\bm A-\bm B)(q_0)
\right. \right. \notag\\
&\left. \left. \hspace{8em}
+\partial_qV(q_0)\bm D(q_0) -\omega^2_\lambda(q_0)\right]\right\}^{-1}
\bm Q^{(1)}_\lambda(q_0-\delta q) .
\label{eq:Q1(q0) from BDF1}
\end{align}
By substituting Eq. (\ref{eq:Q1(q0) from BDF1}) into the canonical-variable condition (\ref{eq:CVC 2Q(A-B)Q=1}), we obtain the algebraic equation for $\omega^2_\lambda$.
As easily confirmed, the degree of the algebraic equation is $2N_M$, 
and one has to choose the correct solution from among the $2N_M$ solutions.
Note that, at the equilibrium $q=0$, we obtain  
the $N_M$ eigenvalues $\omega^2_\lambda(0)\, (\lambda=0,1,\cdots, N_M-1)$
by solving the RPA equation.
This may be regarded as a double degeneracy for each $\lambda$. 
%What is worse, at the equlibrium $q=0$, there are double degeneracies. 
At $q=\delta q$, the degeneracy is lifted, and one has to choose one solution from the two solutions
that are degenerated at $q=0$. Even if we assume the continuity of the solution, it is not trivial which solution of the two to adopt.
Thus, it is not necessarily a simple problem to select the correct
solution from the $2N_M$ solutions to the algebraic equation derived from
the canonical-variable condition (\ref{eq:CVC 2Q(A-B)Q=1}).
%to solve the algebraic equaiton from a simple finite-difference formula
%as above and

Fortunately, there is a way to avoid such ambiguity to determine $\omega^2_\lambda$.
%\begin{align}
%\bm Q^{(1)}_\lambda(q)\cdot \bm P_\lambda(q)=\frac{1}{2}   
%\end{align}
%We shall consider the general coordinate $B(q)\not\equiv 1$.
Below, we shall work in the general coordinate system with $B(q)\not
\equiv 1$. %to show the general expression.
%\begin{align}
%\bm Q^{(1)}_\lambda(q)\cdot B(q)\bm P_\lambda(q)=\frac{1}{2}B(q)   
%\end{align}
%From Eq. (), we obtain
%\begin{align}
%^t\bm Q^{(1)}_\lambda(q)(\bm A(q)-\bm B(q))\bm Q^{(1)}_\lambda(q)=\frac{1}{2}B(q)   
%\end{align}
To simplify the notation, we put $\bm L(q)=(\bm A-\bm B)(q)$ and omit the superscript $(1)$ of $\bm Q^{(1)}_\lambda(q)$.
Then, the canonical-variable condition (\ref{eq:CVC 2Q(A-B)Q=1}) 
can be rewritten as
\begin{align}
  Q_\lambda^{i}(q)L_{ij}(q)  Q_\lambda^{j}(q)=\frac{1}{2}B(q).
\label{eq:QLQ=B/2}
\end{align}
Here, we have employed the Einstein rule for summation. $ Q^{i}_\lambda$ is the $i$-th component of $\bm Q^{(1)}_\lambda$.   
Our ODE for $\bm Q^{(1)}_\lambda$ can be written as
\begin{align}
  B\partial_qV\frac{dQ^{i}_\lambda}{dq}
%&  =\left[(\bm A+\bm B)(\bm A-\bm B)+B\partial_qV\bm D -(\omega_\lambda^2+\gamma)  \right]^{i}_j Q^{j}_\lambda  
%  \notag\\
&  =H^{i}_j Q^{j}_\lambda -(\omega_\lambda^2+\gamma) Q^{i}_\lambda,  
\label{eq:BdqVdQ=HQ-OmegaQ}
\end{align}
with
\begin{align}
\gamma&=-\frac{1}{2}\partial_qB\partial_qV=B\partial_qV\Gamma,\\
  \bm H&=(\bm A+\bm B)(\bm A-\bm B)+B\partial_qV\bm D .
\end{align}
By differentiating (\ref{eq:QLQ=B/2}) with $q$, we obtain
\begin{align}
%  \frac{dQ_\lambda^{i}}{dq}L_{ij}  Q_\lambda^{j}
%+Q_\lambda^{i}\frac{dL_{ij}}{dq}  Q_\lambda^{j}
%+Q_\lambda^{i} L_{ij}  \frac{dQ_\lambda^{j}}{dq}
%=\frac{1}{2} \frac{dB}{dq}
%\notag\\
%\Leftrightarrow
%\hspace*{2em}
%  \frac{dQ_\lambda^{i}}{dq}L_{ij}  Q_\lambda^{i}
  Q_\lambda^{i} \left(L_{ij}+L_{ij}^T\right) \frac{dQ_\lambda^{j}}{dq}
  +Q_\lambda^{i}\frac{dL_{ij}}{dq}  Q_\lambda^{j}
=\frac{1}{2} \frac{dB}{dq}
%
%  Q_\lambda^{i\prime}(q)L_{ij}(q)  Q_\lambda^{i}(q)
%+Q_\lambda^{i}(q)L_{ij}(q)  Q_\lambda^{i\prime}(q)
%+Q_\lambda^{i}(q) L_{ij}^\prime(q)  Q_\lambda^{i}(q)
%=\frac{1}{2} B^\prime(q)
%
\label{eq:dot QLQ=dot B/2}.
\end{align}
By multiplying $B\partial_qV$ and substituting Eq. (\ref{eq:BdqVdQ=HQ-OmegaQ}) into Eq. (\ref{eq:dot QLQ=dot B/2}), we obtain 
\begin{align}
Q_\lambda^{i} \left(L_{ij}+L_{ij}^T\right)
\left[
H^{j}_k Q^{k}_\lambda -(\omega_\lambda^2+\gamma) Q^{j}_\lambda
\right]
  +B\partial_qVQ_\lambda^{i}\frac{dL_{ij}}{dq}  Q_\lambda^{j}
=\frac{1}{2}B\partial_qV\frac{dB}{dq} .
%\notag\\
%Q_\lambda^{i} \left(L_{ij}+L_{ij}^T\right)H^{j}_k Q^{k}_\lambda
%-(\omega_\lambda^2+\gamma) Q_\lambda^{i} \left(L_{ij}+L_{ij}^T\right)Q^{j}_\lambda
%  +B\partial_qVQ_\lambda^{i}\frac{dL_{ij}}{dq}  Q_\lambda^{i}
%=\frac{1}{2}B\partial_qV\frac{dB}{dq}
\end{align}
Noting that
\begin{align}
Q_\lambda^{i} L_{ij}^TQ^{j}_\lambda
= Q_\lambda^{i} L_{ij}Q^{j}_\lambda
=\frac{B}{2},
%=-2(\omega_\lambda^2+\gamma) Q_\lambda^{i} L_{ij}Q^{j}_\lambda
%=-B(\omega_\lambda^2+\gamma) 
\end{align}
we obtain
\begin{align}
  \omega_\lambda^2 %2Q_\lambda^{i} L_{ij}Q^{j}_\lambda
%&  =
%\frac{1}{B}Q_\lambda^{i} \left(L_{ij}+L_{ij}^T\right)H^{j}_k Q^{k}_\lambda
%+\partial_qVQ_\lambda^{i}\frac{dL_{ij}}{dq}  Q_\lambda^{i}
%\notag\\
&  =
\frac{Q_\lambda^{i} \left(L_{ij}+L_{ij}^T\right)H^{j}_k Q^{k}_\lambda}{2Q_\lambda^{i} L_{ij}Q^{j}_\lambda}
+\partial_qVQ_\lambda^{i}\frac{dL_{ij}}{dq}  Q_\lambda^{i}.
\end{align}
By evaluating $d\bm L/dq=dq(\bm A-\bm B)/dq$ with the finite-difference method,
one can determine $\omega^2_\lambda$ uniquely.

%End of Sec. 6
%%%%%%%%%%%%%%%%%%%%%%%%%%%%%%%%%%%%%%%%%%%%%%%%%%%%%%%%%%%%%%%%%%%%%%%%%%%%%%%%%%%%%%

\section{Concluding remarks}

In this paper, we have investigated the non-uniqueness of the solution to the Villars ATDHF equation
reformulated into the ODE for the collective coordinate operator $\hat Q^{(1)}_\lambda$
on the basis of the ASCC theory.
We have seen that, also in the ASCC theory with $\hat Q^{(2)}$,
the equations of motion to determine the collective operator $\hat Q^{(1)}$
are reduced to one ODE for $\hat Q^{(1)}$ of the same form as
in the case without $\hat Q^{(2)}$ [the reformulated Villars equation of
$O(p$)].
%In both of the two cases with and without $\hat Q^{(2)}$,
%the ODE is of the same form, and
%
%The ODE for $\hat Q^{(1)}$ may be regarded as the reformulation of the
%Villars ATDHF equation and the ASCC equation without the $O(p^2)$
%equation of motion.
The aim of this work is not only the elucidation of the reason behind
computational difficulties in the past ATDHF studies.
Together with paper (II), 
this work is the first step for the determination of the collective path
based on the ASCC theory with $\hat Q^{(2)}$.
We have seen that, depending on the curvature of the collective potential
and the mode, arbitrary constants in the solution remain undetermined
%that are not determined
by the initial condition. 
For the lowest mode, the solution around a potential minimum
contains such arbitrary constants, which lead to the non-uniqueness of the
solution and can cause the numerical instability, while 
the solution around a saddle point or a maximum does not contain such an arbitrary
constant and is unique.
These behaviors of the solutions are consistent with the past ATDHF
calculations~\cite{Goeke1981, Goeke1983a,Goeke1983b}.
(Our conclusion on the uniqueness/non-uniqueness of the solutions is consistent with
Ref. \cite{Mukherjee1981}, aside from the solution around a maximum,
that will be numerically examined with the three-level Lipkin model in paper II.)
The (original) Villars equation of $O(p)$ is the differential equation for the
state vector $|\phi(q)\rangle$.
Its reformulation  into the ODE for $\hat Q^{(1)}$, in which
the eigenfrequency $\omega_\lambda^2$ is involved,
enables one to see
the mode-dependence of the solution around the equilibrium point clearly.

We also introduced the vectors $\{\bm Q^{(L)}_\lambda\}$ dual to $\{\bm Q^{(1)}_\lambda\}$ 
and analyzed the non-uniqueness of the solution to the ODE for $\bm Q^{(L)}_\lambda$.
%At a minimum, the lower-mode componets mix in $\hat Q^{(L)}_{\lambda}(q)$,
%while the higher-mode components mix in $\hat Q^{(1)}_{\lambda}(q)$.
%By definition,
The dual vector $\bm Q^{(L)}_\lambda$ satisfies
$\bm Q^{(L)}_{\lambda}\cdot \bm Q^{(1)}_{\mu}=\delta_{\lambda\mu}$.
This may serve as the condition to fix the degrees of freedom of the
arbitrary constants in the solution in the neighborhood of an
equilibrium point.
We also proposed a prescription to obtain the unique solution around the
potential equilibrium point.
To solve the ODE at non-equilibrium points, one has to evaluate the eigenfrequency
squared $\omega^2_\lambda(q)$, that is not so a trivial problem
as we have seen in this paper.
The canonical-variable condition (\ref{eq:CVC 2Q(A-B)Q=1}) determines $\omega^2_\lambda(q)$
at non-equilibrium points in this framework,
while it determines the normalization of the collective operators $(\hat
Q, \hat P)$ in the conventional ASCC theory.

%In this paper, we hac
The non-uniqueness of the solution in the neighborhood of an equilibrium
point is
%may be regarded as
one cause of the numerical instability in the
ATDHF calculation.
However, this is not the only source of the instability.
As we shall see in paper (II), numerical instability occurs
at ordinary (non-equilibrium) points that is not necessarily in the
vicinity of an equilibrium point. 
This is because numerical errors grow with each step of the
integration of the ODE.
In paper (II), we investigate the growth of numerical errors in the ODE for
$\hat Q^{(1)}$  and propose a possible algorithm to determine the collective path
by solving the ODE from a potential minimum to a saddle point.

%%%%%%%%%%%%%%%%%%%%%%%%%%%%%%%%%%%%%%%%%%%%%%%%%%%%%%%%%%%%%%%%%%%%%%%%%%%%%%%%%
\section*{Acknowledgments}
This work was supported by JSPS KAKENHI Grant Number JP21K03563.

%The author thanks K. Matsuyanagi, M. Matsuo, T. Nakatsukasa, and N. Hinohara for fruitful comments.

%%%%%%%%%%%%%%%%%%%%%%%%%%%%%%%%%%%%%%%%%%%%%%%%%%%%%%%%%%%%%%%%%%%%%%%%%%%%%%
\appendix

\section{Non-uniqueness of the solution with the pairing correlation}

In the ASCC theory with $\hat Q^{(2)}$ and the pairing correlation \cite{Sato2018},
the equations of motion are given by
\begin{equation}
 \delta \langle \phi(q)|\hat H_M 
%-\partial_q V\hat Q^{(1)}-\lambda (q) \tilde N
  |\phi(q)\rangle =0,
\label{eq:moving-frame HFB}
\end{equation}
\begin{equation}
 \delta \langle \phi(q)|[\hat H_M, \hat Q^{(1)}] 
-\frac{1}{i}B(q)\hat P -\frac{1}{i}\partial_q V \hat Q^{(2)} |\phi(q)\rangle =0,
\label{eq:moving-frame QRPA1 with Q2}
\end{equation}
\begin{align}
 \delta \langle \phi(q)|
[\hat H_M, \frac{1}{i}B(q)\hat P]
-B(q)C(q)\hat Q^{(1)}-\partial_q V B(q)D_q\hat
 Q^{(1)}-\partial_q\lambda \tilde N
|\phi(q)\rangle =0,
\label{eq:dq moving-frame HFB eq.}
\end{align}
\begin{align}
 \delta \langle \phi(q)|\frac{1}{2}[[\hat H_M ,\hat Q^{(1)}], \hat Q^{(1)}] 
&-B(q) D_q\hat Q^{(1)} %\notag \\
-\frac{i}{2}[\hat H-\lambda \tilde N ,\hat Q^{(2)}]  
\notag\\
& -\frac{i}{4}\partial_q V[\hat Q^{(1)} ,\hat Q^{(2)}]  
|\phi(q)\rangle =0,  \label{eq:p^2 EoCSM with pairing}  
\end{align}
 \begin{align}
\Leftrightarrow 
 \delta \langle \phi(q)|[[\hat H_M ,\hat Q^{(1)}], \hat Q^{(1)}] 
&-2B(q) D_q\hat Q^{(1)} %\notag \\
+\frac{1}{i}[\hat H_M ,\hat Q^{(2)}]  
%\notag\\
%& 
|\phi(q)\rangle =0.  \label{eq:p^2 EoCSM with pairing}  
 \end{align}
 Here, the moving-frame Hamiltonian is given by
\begin{align}
 \hat H_M = \hat H -\lambda \tilde N -\partial_q V \hat Q^{(1)}
\end{align}
with $\tilde N=\hat N-N_0$.
Equations (\ref{eq:moving-frame QRPA1 with Q2})-(\ref{eq:p^2 EoCSM with pairing})
can be rewritten in the matrix form as below.
\begin{align}
&
\begin{pmatrix}
\bm A- \bm B          & -\bm I_2      & -\bm I_2\\ 
\partial_qV \bm D -\omega^2\bm I_2 & \bm A+ \bm B &  \bm 0  \\
2\partial_qV\bm D+\partial_qV\bm C & \bm 0 & \bm A +\bm B
\end{pmatrix} 
\begin{pmatrix}
 \bm Q^{(1)} \\ \bm P \\ \partial_qV \bm Q^{(2)}
\end{pmatrix}
 =
\begin{pmatrix}
\bm 0 \\ 
 \partial_qV \partial_q \bm Q^{(1)} +\partial_q\lambda\tilde N_A\\
 2 \partial_qV \partial_q \bm Q^{(1)}
\end{pmatrix}.
 \label{eq:mfRPA eqs. in matrix form in App.A}
\end{align}
The difference from the case without the pairing correlation is that
the right-hand side of the second equation contains the $\tilde N_A$
term, the A-part of $\tilde N$.
It is easily confirmed that Eq. (\ref{eq:mfRPA eqs. in matrix form})
is reduced to one differential equation below.
\begin{align}
 \left[\left(\bm A+ \bm B \right)\left(\bm A- \bm B \right)
+3\partial_qV\bm D +\partial_qV\bm C -\omega^2
 \right]\bm Q^{(1)}=3\partial_qV\partial_q \bm Q^{(1)}
+\partial_q\lambda \tilde N_A .
\label{eq:ODE with pairing}
\end{align}
By choosing the gauge such that $\partial_q\lambda=0$ (the QRPA gauge),
Eq. (\ref{eq:ODE with pairing}) is reduced to the equation in
the same form as in the case without the pairing correlation.
At an equilibrium point, there exists the  gauge symmetry, and
we can adopt the QRPA gauge with $\partial_q\lambda=0$.
Then, we obtain
 \begin{align}
  \partial_q \bm Q^{(1)}
  &=\frac{1}{3}\left(\partial_qV\right)^{-1}
 \left[\left(\bm A+ \bm B \right)\left(\bm A- \bm B \right)
+3\partial_qV\bm D +\partial_qV\bm C -\omega^2
  \right]\bm Q^{(1)}
%  -\frac{1}{3}
%\frac{\partial_q\lambda}{\partial_qV} \tilde N_A
 \end{align}
This ODE has the same form as in the case without the pairing
correlation, and then the results obtained in Sec. 3 apply to this case.

\section{The $O(p^3)$ equation of motion}

We show the $O(p^3)$ equation of motion, which can be derived similarly to the
lower-order equations~\cite{Matsuo2000, Sato2017a}.
\begin{align}
%\delta\langle\phi(q)|&
%\frac{i}{6}[\hat H,\hat Q^{(3)}]
%-\frac{1}{4} \left(
%[[\hat H, \hat Q^{(2)}],\hat Q^{(1)} ]
%+[[\hat H, \hat Q^{(1)}],\hat Q^{(2)} ]
%\right)
%\notag\\
%&- \frac{i}{6}[[[\hat H, \hat Q^{(1)}], \hat Q^{(1)}], \hat Q^{(1)}]
%%
%+\frac{1}{2}B_2\left([[\hat P,\hat Q^{(1)}],\hat Q^{(1)}]-i[\hat P,\hat Q^{(2)}]\right)
%-\frac{1}{6}B_4\hat P \notag\\
%%
%&-\frac{1}{6} \partial_q V \left( 
%\hat Q^{(4)} 
%-i [\hat Q^{(1)},  \hat Q^{(3)}]
%-\frac{1}{2}
%[\hat Q^{(1)}, [\hat Q^{(1)}, \hat Q^{(2)}]]
%\right)
%-\frac{1}{2}\partial_q B_2  \hat Q^{(2)}  
%|\phi(q)\rangle=0. \notag\\
%\Leftrightarrow \notag\\
%
\delta\langle\phi(q)|&
\frac{i}{6}[\hat H,\hat Q^{(3)}]
-\frac{1}{4} \left(
[[\hat H, \hat Q^{(2)}],\hat Q^{(1)} ]
+[[\hat H, \hat Q^{(1)}],\hat Q^{(2)} ]
\right)
\notag\\
&- \frac{i}{6}[[[\hat H, \hat Q^{(1)}], \hat Q^{(1)}], \hat Q^{(1)}]
%
%+\frac{1}{2}B_2\left([[\hat P,\hat Q^{(1)}],\hat Q^{(1)}]-i[\hat P,\hat Q^{(2)}]\right)
+\frac{1}{2}B_2\left(i[\partial_q \hat Q^{(1)},\hat Q^{(1)}]+\partial_q \hat Q^{(2)}\right)
-\frac{1}{6}B_4\hat P \notag\\
&-\frac{1}{6} \partial_q V \left( 
\hat Q^{(4)} 
-i [\hat Q^{(1)},  \hat Q^{(3)}]
-\frac{1}{2}
[\hat Q^{(1)}, [\hat Q^{(1)}, \hat Q^{(2)}]]
\right)
-\frac{1}{2}\partial_q B_2  \hat Q^{(2)}  
|\phi(q)\rangle=0. 
\label{eq:O(p3) of collective subspace in App. A}
\end{align}
Note that  
$\partial_q\hat Q^{(1)}$ and $\partial_q\hat Q^{(2)}$ contribute to the equation
as well as the third- and fourth-order operators, $\hat Q^{(3)}$ and
$\hat Q^{(4)}$.
While $\partial_q\hat Q^{(2)}$ can be eliminated with the use of the
$q$-derivative of the $O(p)$ equation,
$\partial_q\hat P$ comes in the equation instead.
Moreover, there exists the contribution from $B_4$, the inertial
parameter of the $p^4$ term in the collective Hamiltonian
\begin{align}
 \mathcal{H}(q,p)=V(q)+\frac{1}{2}B_2p^2+\frac{1}{4!}B_4p^4.
\end{align}
$B_4$ is given by
\begin{align}
B_4
=&%
\langle\phi(q)|
\left(
i[\hat H,\hat Q^{(4)}]\right.\notag\\
&
-2[[\hat H,\hat Q^{(3)}], \hat Q^{(1)}]
-2[[\hat H,\hat Q^{(1)}], \hat Q^{(3)}]
-3[[\hat H,\hat Q^{(2)}], \hat Q^{(2)}] 
\notag\\
&
-2i[[[\hat H ,\hat Q^{(2)}], \hat Q^{(1)}], \hat Q^{(1)} ]
-2i[[[\hat H ,\hat Q^{(1)}], \hat Q^{(2)}], \hat Q^{(1)} ]
-2i[[[\hat H ,\hat Q^{(1)}], \hat Q^{(1)}], \hat Q^{(2)} ]
\notag\\
&
\left.
+[[[[\hat H, \hat Q^{(1)}],\hat Q^{(1)}],\hat Q^{(1)}],\hat Q^{(1)}]
\right)
|\phi(q)\rangle .
\end{align}
It might not be a good strategy to employ the $O(p^3)$ equation to
eliminate $\partial_q\hat Q^{(1)}$ for the following reasons.
To close the set of the equations, one has to ignore $\hat Q^{(3)}$ and $\hat Q^{(4)}$.
At the cost of the elimination of $\partial_q\hat Q^{(1)}$,
 $\partial_q\hat Q^{(2)}$ or $\partial_q\hat P$ is involved in the equation.
 It is not trivial whether the $B_4$ contribution should be
included or not.

%%%%%%%%%%%%%%%%%%%%%%%%%%%%%%%%%%%%%%%%%%%%%%%%%%%%%%%%%%%%%%%%%%%%%%%%%%%%%%%%%%%%%%%%%%%%%%%%%%

%\clearpage

\end{document}